\documentclass[11pt,letterpaper,oneside]{article}

\usepackage[margin=1in]{geometry}
\usepackage[T1]{fontenc}
\usepackage{lmodern}
\usepackage{authblk}
\usepackage[round,authoryear]{natbib}
\usepackage{amsmath,amssymb,amsthm,mathtools}
\usepackage{booktabs}
\usepackage[font=small,labelfont=bf]{caption}
\usepackage{enumitem}
\usepackage{microtype}
\usepackage{graphicx}
\usepackage{xspace}
\usepackage{siunitx}
\usepackage{xcolor}
\usepackage{adjustbox}
\usepackage{multirow}

\usepackage[hidelinks]{hyperref}
\usepackage{cleveref}
\hypersetup{
  pdftitle={Localized Conformal Risk Control},
  pdfauthor={Jeongwoo Son and Haeun Moon}
}

\newtheorem{theorem}{Theorem}[section]
\newtheorem{lemma}[theorem]{Lemma}
\newtheorem{proposition}[theorem]{Proposition}

\theoremstyle{definition}

\newcommand{\E}{\mathbb E}
\newcommand{\Pp}{\mathbb P}
\newcommand{\pto}{\xrightarrow{p}}
\newcommand{\one}{\mathbf 1}
\newcommand{\calD}{\mathcal D}
\newcommand{\calF}{\mathcal F}
\newcommand{\calY}{\mathcal Y}
\newcommand{\calX}{\mathcal X}

\newcommand{\CC}{\mathrm{cc}}
\newcommand{\ENV}{\mathrm{env}}

\title{Localized Conformal Risk Control}
\author[1]{Jeongwoo Son}
\author[1,2]{Haeun Moon}
\affil[1]{Department of Statistics, Seoul National University}
\affil[2]{School of Transdisciplinary Innovations, Seoul National University}

\date{}

\begin{document}
\maketitle

\begin{abstract}
Conformal risk control is a distribution-free framework for calibrating prediction sets with finite-sample control of expected loss. However, standard methods use a global threshold and may not adapt to heterogeneity in the covariates. We propose localized conformal risk control (LCRC), which uses a pairwise localizer to estimate conditional risk from covariate-proximate observations. To control the unobserved test loss, we develop two complementary procedures. The candidate-completed construction evaluates a loss curve for each candidate response, which necessitates traversal of the response space. To avoid this burden, we also develop a candidate-free two-envelope rule: a lower loss envelope certifies a common local-risk tolerance, whereas an upper envelope supplies a deployment threshold. Together, these procedures extend Guan's localized conformal prediction from zero-one miscoverage to general bounded monotone losses. Using center-symmetrized localization, both procedures retain finite-sample marginal validity, and under regularity conditions, yield prediction sets whose conditional risk converges to the target level $\alpha$. On disease-causing gene prioritization and protein-family retrieval, domain-specific localizers yield substantially smaller prediction sets than benchmark methods while achieving the target risk.
\end{abstract}

\section{Introduction}
In many domains, quantifying the uncertainty of machine learning models is critical. Conformal prediction (CP) offers a rigorous framework for constructing prediction sets on top of any black-box algorithm, without imposing model or distributional assumptions. Conformal risk control (CRC) extends this framework beyond prediction tasks to general outcome spaces and loss functions \citep{angelopoulos2024crc}, enabling its use across a variety of tasks including image segmentation and disease-causing gene detection, where task-specific notions of error go beyond binary miscoverage. 

However, standard CRC uses the calibration data to select a global threshold that provides marginal guarantee; the risk is controlled across queries on average. 
In practice, it is often more important to control loss according to the characteristics of an incoming query, which calls for conditional risk control guarantees.
Exact conditional control, however, cannot be achieved nontrivially in a distribution-free, finite-sample setting \citep{vovk2012conditional, barber2021limits}. Nevertheless, for conventional prediction tasks with \(0\)-\(1\) miscoverage loss, a substantial literature has pursued conditional performance through heteroskedasticity-adaptive nonconformity scores \citep{lei2018, romano2019cqr}, localized calibration \citep{guan2023lcp}, and other relaxed notions of conditional coverage \citep{gibbs2025conditional}.
Yet, analogous efforts for general loss functions are rare. This work fills this gap by extending localized calibration to general risk control.

Risk control requires accounting for how the test loss varies with the prediction set threshold, even though the test response in unobserved.
Let $n$ denote the calibration sample size and index $n+1$ denote the test point index. 
For each candidate response $y$, completing the test point as $(X_{n+1},y)$ produces candidate-specific loss curves over the threshold and therefore a candidate-dependent calibration criterion.
Traversing the response space may be feasible for simple spaces, but is generally impractical for structured or high-dimensional outcomes.
A possible choice to circumvent this traversal is to replace the unobserved candidate-dependent test loss with its upper bound $B$, as in the original CRC framework \citep{angelopoulos2024crc}. 
However, naively applying this $B$-padding strategy to the localized construction does not guarantee marginal risk control (See a counterexample in Appendix~\ref{app:counterexample}).

Motivated by localized conformal prediction (LCP) of \cite{guan2023lcp}, we propose a new method, \emph{localized conformal risk control} (LCRC), that extends the center-symmetrized localization principle to bounded losses that are monotone in a nested prediction-set parameter.
Our contributions are as follows.
\begin{itemize}
  \item We introduce \emph{candidate-completed} LCRC. For each candidate response, it solves a localized empirical-risk problem centered at all $n+1$ observations to preserve permutation equivariance, then calibrates a common local-risk tolerance through the average of realized loss across centers. Under exchangeability, this symmetric construction gives finite-sample marginal risk control.
  \item We derive a \emph{candidate-free two-envelope} implementation. Both lower and upper envelopes of the test loss curve play key roles in obtaining theoretical guarantees while bypassing candidate-dependent terms. A lower envelope is used to upper-bound the candidate-specific calibration loss, while an upper envelope produces a deployment threshold that dominates every candidate-completed threshold. 
  \item We prove asymptotic pointwise \emph{conditional} exactness for both procedures under localized-risk consistency and continuous risk, and verify the consistency conditions for a shrinking box-kernel localizer.
\end{itemize}

Two approaches to enhance conditional coverage of conformal prediction sets are particularly relevant to our discussion: the framework of \cite{gibbs2025conditional} and LCP by \cite{guan2023lcp}. The framework of Gibbs relaxes full conditional coverage by targeting coverage under covariate shift whose density ratios lie in a prespecified function class $\mathcal F$. However, choosing a class that captures relevant heterogeneity can be challenging in practice. 
\cite{blot2025aacrc} proposes automatically adaptive conformal risk control (AA-CRC) that extends this approach to general monotone losses, while addressing the class selection challenge with an algorithm that learns the conditioning function class from data. Even so, its risk guarantees remain relative to the resulting class; in addition, learning an error-predictive function class requires usage of labeled samples which could otherwise be used for calibration. 

Localized conformal prediction (LCP) offers an alternative way to address heterogeneity. Recall that conformal prediction sets are constructed by thresholding a nonconformity score, a measure of how unusual a candidate response is relative to the prediction model. LCP uses a localizer $H$, encoding covariate similarity, to form a weighted score distribution centered at the test point. This reweighted distribution serves as an estimator of the conditional nonconformity score distribution at the test covariate. 
Naively using the $1-\alpha$ quantile of this weighted distribution as the cutoff would violate marginal guarantee as the data points are no longer exchangeable after reweighting. Thus, LCP constructs weighted distributions centered at all $n+1$ points, and then adjusts a common quantile level so that the proportion of data points having scores smaller than their respective local thresholds is at least $1-\alpha$. 
The procedure is repeated for all candidate responses. The symmetric construction yields finite-sample marginal coverage. In addition, under suitable regularity assumptions, LCP achieves asymptotic conditional coverage. This approach can be particularly appealing when reliable similarity can be easier to specify than a function class that captures relevant heterogeneity.
This motivates extending LCP's construction to bounded monotone losses, with the aim of adapting to heterogeneous risks while retaining finite-sample marginal risk control. 

Other nearby works address complementary settings. Localized adaptive risk control   extends the Gibbs-style conditional guarantee to an online procedure with long-run guarantees \citep{zecchin2024larc}; weighted CRC targets an externally shifted covariate law \citep{zecchin2025wcrc}; non-exchangeable CRC quantifies degradation when exchangeability fails \citep{farinhas2024nonx}; and conditional conformal risk adaptation develops adaptive scores and stratified procedures for segmentation task \citep{luo2025cra}. Our focus is on risk control in the batch setting for one exchangeable future test point, with adaptation provided by a test-covariate-dependent localizer. 

\section{Localized Conformal Risk Control}
\label{sec:method}

Let $Z_i=(X_i,Y_i)\in\calX\times\calY$ for $i=1,\ldots, n,N$ where $N=n+1$. We observe the calibration sample $Z_{1:n}$ and the test covariate $X_N$, while the test response $Y_N$ remains unobserved. Throughout, we condition on the training data and treat the fitted components, such as the predictor, as fixed.  We assume that $Z_{1:N}$ are exchangeable. 

Let $\Lambda=[\lambda_{\min},\lambda_{\max}]\subset\mathbb R$ be compact. For each $x \in \calX$, let $\{C_\lambda(x): \lambda\in\Lambda\}$ be nested prediction sets indexed by a conservativeness parameter $\lambda$, with $C_\lambda(x)\subseteq C_{\lambda'}(x)$ whenever $\lambda\le\lambda'$. 
We consider a loss function $\ell$ such that, for every $z=(x,y) \in \calX \times \calY$, the loss curve 
\begin{equation}
    L(z,\lambda):=\ell(C_\lambda(x),y),\qquad \lambda \in \Lambda
    \label{eq:loss-assump}
\end{equation}
is $[0,B]$-valued, non-increasing, and right-continuous in $\lambda$. The target level of risk is denoted as $\alpha\in(0,B)$. 

A localizer is a nonnegative array $H_{ij}=H_{ij}(X_{1:N})$ with positive row sums, where $H_{ij}$ specifies the relevance of
observation $j$ to the center $X_i$. Define the normalized weights
\begin{equation}
  w_{ij}=\frac{H_{ij}}{\sum_{k=1}^N H_{ik}},
  \qquad \sum_{j=1}^Nw_{ij}=1.
  \label{eq:weights-main}
\end{equation}
We require the weight construction to be
permutation-equivariant. Specifically, for any permutation
$\pi$ of $\{1,\ldots,N\}$, let
$X_{1:N}^{\pi}=(X_{\pi(1)},\ldots,X_{\pi(N)})$ denote the reordered
covariate vector. Applying the same weighting rule to this vector
must yield
\[
  w_{ij}(X_{1:N}^{\pi})
  =w_{\pi(i),\pi(j)}(X_{1:N})
  \hspace{3pt} \text{ for }i,j=1,\ldots,N.
\]
We also assume the measurability conditions in Appendix~\ref{app:measurability}.

\paragraph{Candidate-completed LCRC}
For a candidate response $y\in\calY$, complete the test observation by
\[
  Z_j^y=Z_j \text{ for } j\leq n,\qquad Z_N^y=(X_N,y)
\]
and let $L_j^y(\lambda)=L(Z_j^y,\lambda)$. For a common tolerance level $\beta\in[0,B]$, define at each center $i$ the smallest threshold for which the locally weighted empirical risk is at most $\beta$:
\begin{equation}
  \widehat\lambda_i^y(\beta)
  =\inf\left\{\lambda\in\Lambda:
  \sum_{j=1}^Nw_{ij}L_j^y(\lambda)\leq\beta\right\},
  \label{eq:inner-main}
\end{equation}
whenever the set is nonempty. Right-continuity of the loss with respect to $\lambda$ makes this infimum feasible. Let $\calD_y$ be the set of tolerances $\beta$ for which all $\widehat\lambda_i^y(\beta)$ for $i=1,...,N$ are defined, and set
\begin{align}
  A_y(\beta)&=\frac1N\sum_{i=1}^N
  L_i^y\bigl(\widehat\lambda_i^y(\beta)\bigr),
  \label{eq:outer-average-main}\\
  \calF_y&=\{\beta\in\calD_y:A_y(\beta)\leq\alpha\}.
  \label{eq:outer-main}
\end{align}
Throughout, we refer to \eqref{eq:inner-main} as \emph{inner} problems and \eqref{eq:outer-main} as \emph{outer} problems.
We assume $\calF_y\neq\varnothing$ for every candidate response $y$ in this candidate-completed construction. 
A sufficient condition for non-emptiness is $w_{ii}>0$ for every center $i$ and $L(z,\lambda_{\max})=0$ for every $z$.
Under these conditions, all local thresholds $\widehat\lambda_i^y(0)$ are well defined, and positive self-weights imply $A_y(0)=0$ which makes $0\in\mathcal F_y$.

For a fixed $y$, increasing the common local-risk tolerance $\beta$ relaxes the local constraint, yielding smaller or unchanged thresholds $\widehat\lambda_i^y(\beta)$ and hence less conservative prediction sets. Consequently, the average loss $A_y(\beta)$ is non-decreasing in $\beta$. Therefore, we seek the smallest thresholds obtainable while maintaining the average loss constraint $A_y(\beta)\le\alpha$, and define
\begin{equation}
  \lambda_i^\circ(y)
  =\inf_{\beta\in\calF_y}\widehat\lambda_i^y(\beta).
  \label{eq:boundary-main}
\end{equation}
We take the infimum over feasible tolerance rather than directly evaluating the thresholds at $\sup\mathcal F_y$, which may itself be infeasible because $A_y$ can jump. Since $\widehat\lambda_i^y(\beta)$ decreases to $\lambda_i^\circ(y)$ as $\beta$ increases within $\calF_y$, right-continuity makes
this feasible-side thresholds retain the average-loss bound:
\begin{equation}
\frac1N\sum_{i=1}^NL_i^y\bigl(\lambda_i^\circ(y)\bigr)\leq\alpha.
  \label{eq:closed-average-main}
\end{equation}
The construction above gives a test-center threshold $\lambda_N^\circ(y)$ for each candidate response $y$. Since the true response $Y_N$ is unobserved, we deploy a single threshold that is at least as large as every candidate specific test threshold: 
\begin{equation}
 \widehat\lambda_* = \sup_y \lambda_N^\circ(y)   
\end{equation}

\begin{theorem}[Finite-sample validity of candidate-completed LCRC]
\label{thm:cc-main}
Under the preceding assumptions of exchangeability and permutation-equivariant weights, suppose $\calF_y\neq\varnothing$ for every $y$. Then 

\begin{equation}
  \E\bigl[L(Z_N,\widehat\lambda_*)\bigr]\leq\alpha.
  \label{eq:cc-guarantee-main}
\end{equation}
\end{theorem}

The proof is given in Appendix~\ref{app:finite-sample}.

For prediction sets defined by a nonconformity score $V(x,y)$ as $C_\lambda(x)=\{y:V(x,y)\leq\lambda\}$, consider the usual $0$-$1$ miscoverage loss $L((x,y),\lambda)=\one\{y \notin C_\lambda(x)\}$ in conformal prediction. The local thresholds then become weighted $(1-\beta)$-quantiles of the augmented scores, while the
outer constraint $A_y(\beta)\le\alpha$ requires average inclusion across centers to be at least $1-\alpha$.  
In this setting, the calibration procedures reduce to that of LCP by \cite{guan2023lcp}; see Appendix~\ref{app:lcp} for details. 

\newpage
\section{Candidate-Free Two-Envelope LCRC}
\label{sec:envelope}

The candidate-completed construction in the preceding section matches the idea of \emph{full} conformal procedures, but it requires solving the candidate-completed problem across the response space. Exhaustive evaluation is computationally prohibitive when $\calY$ is multidimensional, combinatorial, not naturally represented as a Euclidean search space, or otherwise structured. The goal of this section is to remove the search over $\calY$ while preserving finite-sample validity.
A natural shortcut is to replace the candidate-specific test loss curve $q_y(\lambda)=L((X_N,y),\lambda)$ by its upper bound $B$ whenever it appears in the procedure, expecting such conservative replacement to preserve risk control. However, at a fixed tolerance $\beta$, the $B$-padded inner constraints select overly conservative thresholds, which can artificially reduce the observed local losses; the outer step may then accept a tolerance that is too large and invalidate the desired guarantee. The counterexample in Appendix~\ref{app:counterexample} demonstrates
that the resulting marginal risk can exceed $\alpha$. 
This motivates also considering a lower bound of $q_y$. 

Suppose we have two candidate-independent envelopes $\underline q,\overline q:\Lambda\to[0,B]$ that are non-increasing and right-continuous in $\lambda$, and satisfy
\begin{equation}
  \underline q(\lambda)\leq q_y(\lambda)\leq\overline q(\lambda)
  \quad\text{for all }y\in\calY,\ \lambda\in\Lambda.
  \label{eq:env-bounds-main}
\end{equation}
To separate the contribution of the observed calibration data from the contribution of candidate-specific test loss to the local empirical risk, write $L_j(\lambda)=L(Z_j,\lambda)$ for $1 \leq j \leq n$. For each center $1 \leq i \leq N$, let
\begin{equation}
  r_i(\lambda)=\sum_{j=1}^nw_{ij}L_j(\lambda)
  \label{eq:known-risk-main}
\end{equation}
denote the contribution of the observed calibration data. For a common local-risk tolerance $\beta\in[0,B]$, the constraint defining the candidate-completed threshold can be written as
\begin{equation}
\label{eq:inner-rewritten}
    r_i(\lambda)+w_{iN}q_y(\lambda)\leq\beta.
\end{equation}

Replacing the candidate-specific curve $q_y$ by its lower or upper envelope gives two candidate-independent thresholds
\begin{align}
  \widehat\lambda_i^-(\beta)
  &=\inf\{\lambda\in\Lambda:r_i(\lambda)+w_{iN}\underline q(\lambda)\leq\beta\},
  \label{eq:env-low-main}\\
  \widehat\lambda_i^+(\beta)
  &=\inf\{\lambda\in\Lambda:r_i(\lambda)+w_{iN}\overline q(\lambda)\leq\beta\}.
  \label{eq:env-up-main}
\end{align}
For every candidate $y$, the lower-envelope constraint \eqref{eq:env-low-main} relaxes the candidate-completed constraint \eqref{eq:inner-rewritten}, whereas the upper-envelope constraint \eqref{eq:env-up-main} tightens it. We therefore restrict
attention to tolerances $\beta$ for which the upper-envelope
constraint admits at least one $\lambda\in\Lambda$ at every
center. 
Since $r_i(\lambda)+w_{iN}\overline q(\lambda)$ is
non-increasing in $\lambda$, its smallest value occurs at
$\lambda_{\max}$. Therefore, the upper-envelope problem at center $i$
is feasible exactly when
$r_i(\lambda_{\max})
+w_{iN}\overline q(\lambda_{\max})\leq\beta$.
The common local-risk tolerance domain is therefore
\begin{equation}
  \calD_{\ENV}
  =
  \left[
    \max_{1\leq i\leq N}
    \left\{
      r_i(\lambda_{\max})
      +w_{iN}\overline q(\lambda_{\max})
    \right\},
    B
  \right]
  \label{eq:env-domain-main}
\end{equation}
For every $\beta\in\calD_{\ENV}$, all three thresholds $\widehat\lambda_i^-(\beta), \hspace{3pt}\widehat\lambda_i^y(\beta) , \text{ and } \widehat\lambda_i^+(\beta)$ are well defined for all $1 \leq i \leq N$ and $\ y\in\calY$.
For $\beta\in\mathcal D_{\mathrm{env}}$, define
\begin{equation}
  U_{\ENV}(\beta)=\frac1N\left[
  \sum_{i=1}^nL_i\bigl(\widehat\lambda_i^-(\beta)\bigr)
  +\overline q\bigl(\widehat\lambda_N^-(\beta)\bigr)
  \right]
  \label{eq:env-certificate-main}
\end{equation}
Because the lower-envelope thresholds are no larger than the corresponding candidate-completed thresholds, the corresponding calibration losses are no smaller. Replacing $q_y$ by its upper envelope $\overline q$ then gives $U_{\mathrm{env}}(\beta)\ge A_y(\beta)$ for every
candidate $y$. 
We therefore retain the tolerances
 $\calF_{\ENV}=\{\beta\in\calD_{\ENV}:U_{\ENV}(\beta)\leq\alpha\}$. 

The upper-envelope threshold
at the test center is used for deployment. 
If $\calF_{\ENV}\neq\varnothing$, we use the same infimum over feasible tolerances as in Section~\ref{sec:method} and define 
\begin{equation}
  \widehat\lambda_{\ENV}
  =
  \inf_{\beta\in\calF_{\ENV}}
  \widehat\lambda_N^+(\beta).
  \label{eq:env-deploy-main}
\end{equation}
A sufficient condition for non-emptiness of $\calF_{\ENV}$ is similar to that in Section~\ref{sec:method}. Suppose $w_{ii}>0$ for every center $i$, $L(z,\lambda_{\max})=0$ for every $z$, and $\overline q(\lambda_{\max})=0$.
Then, $\calD_{\ENV}=[0,B]$, $U_{\ENV}(0)\leq B/N$, and consequently, $0\in\mathcal F_{\mathrm{env}}$ whenever $\alpha\ge B/N$.

\begin{theorem}[Finite-sample validity of two-envelope LCRC]
\label{thm:env-main}
In addition to the assumptions of Theorem~\ref{thm:cc-main}, suppose $\calF_{\ENV}\neq\varnothing$. Then 
\begin{equation}
\begin{aligned}
  \widehat\lambda_{\ENV} &\geq \widehat\lambda_* = \sup_y \lambda_N^\circ(y) , \\
  \E[L(&Z_N,\widehat\lambda_{\ENV})]\leq\alpha.
\end{aligned}
  \label{eq:env-guarantee-main}
\end{equation}
\end{theorem}
The proof is given in Appendix~\ref{app:envelope}. 

\paragraph{Possible adjustment to the localizer}
When the test point has little similarity to the calibration points, its self-weight $w_{NN}$ would be large. This may make the upper-envelope deployment using $\widehat\lambda_N^+(\beta)$ conservative. An optional adjustment is to assign the same self-weight to every center:
\begin{equation}\label{eq:self-mass}
	w_{ii}^{(\eta)}=\eta, \hspace{5pt}
	w_{ij}^{(\eta)}
	=(1-\eta)
	\frac{H_{ij}}{\sum_{k\neq i}H_{ik}} \hspace{5pt} \text{ for }
	 j\neq i,
\end{equation}
for $1\leq i \leq N$, where $\eta\in(0,1]$ is chosen in advance and $\sum_{k\ne i}H_{ik}>0$ for every center. 
This weight replacement preserves row normalization and permutation equivariance.
Thus, the finite-sample guarantees of Theorems~\ref{thm:cc-main} and \ref{thm:env-main} continue to hold under their remaining assumptions.
Reducing $\eta$ downweights the test loss envelope at the test-center, but also reduces the observed self-loss to $w_{ii}^{(\eta)} L_i(\lambda)$ at every center $1\leq i \leq n$. Since both the calibration and the deployment are affected, a smaller $\eta$ need not yield a less conservative final prediction set.

\section{Asymptotic Conditional Guarantees}
\label{sec:conditional}

We now fix a query covariate $X_N=x_0$ and let $Z_1,\ldots,Z_n\stackrel{\mathrm{iid}}{\sim}P$ be a calibration sample. For a fixed measurable version of the conditional law,
define the conditional risk
\begin{equation}
  r_x(\lambda) =\E[L((x,Y),\lambda)\mid X=x].
  \label{eq:cond-risk-main}
\end{equation}
We seek conditions under which the sequence of deployed thresholds $\widehat\lambda_n(x_0)$ achieves the pointwise conditional exactness:
\[
r_{x_0}(\widehat\lambda_n)\pto\alpha \qquad\text{as } \hspace{5pt} n\to\infty.
\] 
Throughout this section, we use the subscript $n$ to indicate sample-size dependence. We assume $w_{ii, n}>0$ for every center $i$ and $L(z,\lambda_{\max})=0$ for every $z$ that ensure $\mathcal F_{y, n} \neq \varnothing$ for every candidate $y$ and every $n$. For the envelope version, we additionally assume $\overline q(\lambda_{\max})=0$ which yields $\mathcal F_{\mathrm{env}, n} \neq \varnothing$ whenever $\alpha\ge B/N$.

Fix $\tau>0$ such that
$\mathcal I_+=[\alpha-2\tau,\alpha+2\tau]\subset(0,B)$.
Assume that $r_x$ is continuous in $\lambda$ for every $x\in\calX$ and
\[
  \inf_x r_x(\lambda_{\min})>\alpha+2\tau.
\]
Together with terminal zero loss, these conditions ensure that each conditional risk curve attains every level in $\mathcal I_+$.

Recall that the inner problems \eqref{eq:inner-main}, \eqref{eq:env-low-main}, and \eqref{eq:env-up-main} constrain estimates of the true conditional risk curve $r_{X_i}(\lambda)$.
For the candidate-completed version, define the local risk estimate and its uniform approximation error by
\begin{align}
  \widehat r_{i,n}^y(\lambda)
  & =\sum_{j=1}^{N}w_{ij,n}L_j^y(\lambda),
  \label{eq:cc-local-risk-main}\\
  e_{i,n}^{\CC}
  & =\sup_{y\in\calY}\sup_{\lambda\in\Lambda}
    |\widehat r_{i,n}^y(\lambda)-r_{X_i}(\lambda)|.
  \label{eq:cc-error-main}
\end{align}
For the two-envelope method, let
$q^-=\underline q$ and $q^+=\overline q$.
The corresponding local risk estimate and approximation error are
\begin{align}
  \widehat r_{i,n}^{\sigma}(\lambda)
  &=\sum_{j=1}^{n}w_{ij,n}L_j(\lambda)
    +w_{iN,n}q^{\sigma}(\lambda),
  \label{eq:env-local-risk-conditional-main}\\
    e_{i,n}^{\ENV} &=\max_{\sigma\in\{-,+\}}\sup_{\lambda\in\Lambda}
    |\widehat r_{i,n}^{\sigma}(\lambda)-r_{X_i}(\lambda)|
  \label{eq:env-error-main}
\end{align} where $\sigma\in\{-,+\}$.
For either method $m\in\{\CC,\ENV\}$, the consistency
conditions require the approximation errors to vanish at the test center and on average across the calibration centers:
\begin{equation}
  e_{N,n}^{m}\pto0,
  \qquad
  \frac1n\sum_{i=1}^{n}e_{i,n}^{m}\pto0
  \label{eq:average-consistency-main}
\end{equation}
The following theorem concerns the deployed thresholds, now indexed by sample size: 
$\widehat\lambda_n^{\CC} = \widehat\lambda_*$ and $\widehat\lambda_{\ENV,n}=\inf_{\beta\in\calF_{\ENV,n}}\widehat\lambda_{N,n}^{+}(\beta)$. 

\begin{theorem}[Conditional exactness]
\label{thm:exactness-main}
Under the preceding terminal-zero-loss conditions and regularity assumptions,  
	if \eqref{eq:average-consistency-main} holds with $m=\CC$, then
	\begin{equation}
		r_{x_0}(\widehat\lambda_n^{\CC})\pto\alpha,
		\label{eq:cc-exact-main}
	\end{equation}
	and if \eqref{eq:average-consistency-main} holds with $m=\ENV$, then
	\begin{equation}
		r_{x_0}(\widehat\lambda_{\ENV,n})\pto\alpha.
		\label{eq:env-exact-main}
	\end{equation}
\end{theorem}

The proof is given in Appendix~\ref{app:asymptotic}. 

The following decomposition clarifies the requirements for the consistency conditions in \eqref{eq:average-consistency-main}. 
\begin{equation*}
\begin{aligned}
  \widehat r_{i,n}^y(\lambda)-r_{X_i}(\lambda)
  &=\sum_{j=1}^n w_{ij,n}\bigl\{L_j^y(\lambda)-r_{X_j}(\lambda)\bigr\}\\
  &\quad+\sum_{j=1}^n w_{ij,n}\bigl\{r_{X_j}(\lambda)-r_{X_i}(\lambda)\bigr\}\\
  &\quad+w_{iN,n}\bigl\{q_y(\lambda)-r_{X_i}(\lambda)\bigr\}.
\end{aligned}
\end{equation*}

The first term is a weighted sum of sample fluctuations of the observed
losses, which are mean zero and independent given the covariates. 
This term is small when no single observation carries much weight. The second term is localization bias,
arising from differences between conditional risk curves; it is small
when the weights concentrate on calibration points near $X_i$ and
$r_x(\lambda)$ is continuous in $x$, uniformly over $\lambda$. The absolute
value of the third term is at most $Bw_{iN,n}$, so it vanishes as the
weight on the test point tends to zero. Replacing $q_y$ by $q_n^\pm$ gives
the same decomposition for the envelope version.
The first two terms capture the main trade-off in local risk estimation. For kernel-based localizers, this trade-off is controlled by the bandwidth; it must shrink to reduce localization bias, but slowly enough for the local effective sample size to diverge. The following proposition verifies these requirements for the box localizer. The proof is given in Appendix~\ref{app:box}.

\begin{proposition}[A concrete localizer]
\label{prop:box-main}
Suppose $\calX=[0,1]^d$,
$x_0\in\calX$, $P_X$ has a density bounded below by a positive constant,
$(x,\lambda)\mapsto r_x(\lambda)$ is continuous on the compact set
$[0,1]^d\times\Lambda$,
and a bandwidth sequence $h_n>0$ satisfies
$h_n\to0$ and
$nh_n^d/\log n\to\infty$. For the box localizer
\begin{equation}
  H_{ij,n}=\one\{\|X_i-X_j\|_\infty\leq h_n\}
  \label{eq:box-main}
\end{equation}
and any envelopes satisfying the standing assumptions, we have 
$\max_i e_{i,n}^{\CC}\pto0$ and $\max_i e_{i,n}^{\ENV}\pto0
$ which are stronger than \eqref{eq:average-consistency-main}. Thus \eqref{eq:average-consistency-main} holds for both methods.
\end{proposition}

\section{Results}

We present results on synthetic data and two real data tasks: phenotype-based gene prioritization and protein-family retrieval. The synthetic setting uses a small finite response space, allowing comparison of candidate-completed and candidate-free versions of our method. Two real data tasks assess the method when covariates lie in complex, non-Euclidean spaces and the true response sets vary substantially in size across queries.
In all three tasks, we compare global CRC, LCRC variants, and AA-CRC variants at target risk $\alpha=0.1$. 
We consider two settings. In equal-total-budget setting, AA-CRC variants use 25\% of available data for function-class learning and the remaining 75\% for calibration. In equal-calibration-size setting, non-AA-CRC methods restrict their calibration data to the 75\% AA-CRC variants use. 
As in the original paper \citep{blot2025aacrc}, the AA-CRC variants use learned random forest (RF) leaf indicators as the function class. 

\subsection{Synthetic data}\label{sec:simulation}

We use a heteroskedastic model with exactly computable conditional risk. Draw $X\sim\mathrm{Unif}[-1,1]$ and
\[
\begin{aligned}
  W&=\mu(X)+\sigma(X)\varepsilon, \quad \varepsilon\sim\mathcal N(0,1)\\
  \mu(x)&=1.25\sin(\pi x)+0.25x\\
  \sigma(x)&=0.65+0.55\,\operatorname{expit}(4x)
\end{aligned}
\]
Quantizing $W$ at $-1.5,-0.5,0.5,1.5$ gives \newline $Y\in\{-2,-1,0,1,2\}$. A multinomial logistic model $\widehat p(k\mid x)$ 
is fitted once on an independent training set 
and then held fixed. Let $\widehat m(x)=\sum_{k=-2}^2 k \hspace{2pt}\widehat p(k\mid x)$ denote the fitted conditional mean. For $\lambda\in[0,4]$, we calibrate
\[
\begin{aligned}
  C_\lambda(x)
  &=[\widehat m(x)-\lambda,\widehat m(x)+\lambda],\\
  L((x,y),\lambda)
  &=\frac{1}{4}\text{dist}(y, C_\lambda(x)) = \frac{(|y-\widehat m(x)|-\lambda)_+}{4}
\end{aligned}
\]
where $a_+ = \max\{0, a\}$. This loss function measures the distance from the true $y$ to the prediction set, providing a continuous analogue of the discrete $0$-$1$ miscoverage loss. 

Let $p_k(x)=\Pp(Y=k\mid X=x)$, then
\[
\begin{aligned}
  r_{x}(\lambda)
  &= \E[L((x,Y),\lambda) \mid X=x] \\
  &=\frac14\sum_{k=-2}^2p_k(x)(|k-\widehat m(x)|-\lambda)_+,
\end{aligned}
\]
is computed exactly from the known data-generating process.
For a test covariate $x_0$, let $m_0=\widehat m(x_0)$. The envelopes for $q_y(\lambda)=L((x_0,y),\lambda)$ can be computed as
\[
\begin{aligned}
  \underline q(\lambda)
  &= \min_{y \in \calY} q_y(\lambda) = \frac{(|m_0-\operatorname{round}(m_0)|-\lambda)_+}{4},\\
  \overline q(\lambda)
  &= \max_{y \in \calY} q_y(\lambda) = \frac{(2+|m_0|-\lambda)_+}{4}
\end{aligned}
\] 
and we refer to them as closed-form envelopes. 
The RF for AA-CRC predicts the absolute residual 
\newline
$|y-\widehat m(x)|$. 
We also report a fixed-class variant that is not exactly AA-CRC as originally proposed but combines two frameworks: the penalized RKHS version of \citet{gibbs2025conditional} and the integrated-loss objective of AA-CRC. Unlike the original AA-CRC, this variant does not learn a function class and therefore uses labeled data in the same way as the non-AA-CRC methods. 

In terms of achieved true-conditional risk $r_{x}(\widehat\lambda(x))$, 
Global CRC achieves average near $\alpha$ but a broad 5th-95th percentile range $[0.0635,0.1359]$. Candidate-completed LCRC tightens its range to $[0.0810,0.1161]$, while its calibrated radius vary across covariates similarly to those of the conditional oracle. 
The envelope variants closely track candidate-completed LCRC. AA-CRC tends to be overly conservative in this problem. 

We also examine the performance of LCRC as the sample size grows. As suggested in Theorem~\ref{thm:exactness-main}, $r_{x}(\widehat\lambda(x))$ converges to the target $\alpha$ pointwise.
The full results and additional experimental details are in Appendix~\ref{app:synthetic}. 

\subsection{Phenotype-based Gene Prioritization}
\label{sec:exomiser}

Identifying disease-causing genes in patients with rare diseases informs diagnosis and treatment decisions. We use the phenotype-only configuration of Exomiser  \citep{exosim_smedley2015} which prioritizes genes based on patient phenotype profiles represented as sets of Human Phenotype Ontology (HPO) terms. The PhEval dataset \citep{bridges2025pheval} comprises 4,677 cases. Each case provides a phenotype profile $X$  as the covariate, an expert-annotated causal-gene set $Y$ as the response, and the corresponding Exomiser rankings.

For a phenotype profile $x$, let $g_{x, k}$ denotes the $k$-th ranked gene with ties following the fixed result ordering. The nested prediction sets consist of the top-ranked genes: 
\[
 C_{\lambda}(x)=\{g_{x,j}:1\leq j\leq \lambda\},
\]

We first consider the false-negative rate
\[
 L_{\mathrm{FNR}}((x,Y),\lambda)
 =\frac{|Y\setminus C_{\lambda}(x)|}{|Y|}
\]
which measures the fraction of causal genes missed.
To also account for functional proximity, we use a Gene Ontology (GO)-based
distance-to-set loss.
Let $S_{\mathrm{GO}}(g,h)$ measure the similarity between the GO Biological Process annotations of genes $g$ and $h$, and define their functional dissimilarity as $d_{\mathrm{GO}}(g,h)=1-S_{\mathrm{GO}}(g,h)$
\footnote{Let $A_g$ denote the set of Biological Process (BP) terms associated with
gene $g$. For BP terms $a$ and $b$, the Wang similarity
$s_{\mathrm W}(a,b)\in[0,1]$ compares their weighted ancestor graphs through the normalized contribution of shared ancestors \citep{exosim_wang2007}. 
These term-level similarities are aggregated by best-match averaging:
\[
\begin{aligned}
 M(A,B)
 &=\sum_{a\in A}\max_{b\in B}s_{\mathrm W}(a,b),\\
 S_{\mathrm{GO}}(g,h)
 &=\frac{M(A_g,A_h)+M(A_h,A_g)}
         {|A_g|+|A_h|}.
\end{aligned}
\]We compute these similarities with \texttt{GOSemSim} \citep{exosim_yu2010}.}.
The GO-based prediction set loss is
\begin{equation*}
\begin{aligned}
 L_{\mathrm{GO}}((x,Y),\lambda)
 &=\frac{1}{|Y|}
   \sum_{y\in Y}
   \min_{g\in C_{\lambda}(x)}d_{\mathrm{GO}}(y,g)
\end{aligned}
\label{eq:exomiser-go-loss}
\end{equation*} with loss one for an empty prediction set.
For each causal gene, the distance to its most functionally similar gene in the predicted list is computed. The average serves as the loss. 
This parallels the synthetic distance-to-interval loss by giving
partial credit to a close prediction rather than treating every
miss as identical. Both losses lie in $[0,1]$, are non-increasing in $\lambda$, and
vanish when all causal genes are included.

Let $ \overline X=\bigcup_{h\in X}\operatorname{Anc}(h)$ denote the HPO profile obtained by expanding $X$ to include ancestor terms. We define the localizer 
\[
 H(X_i,X_j)=
 \frac{\sum_{h\in\overline X_i\cap\overline X_j}\operatorname{IC}(h)}
      {\sum_{h\in\overline X_i\cup\overline X_j}\operatorname{IC}(h)},
\]
where $\operatorname{IC}(h)=-\log(n_h/n_G)$ is the \emph{information content} of term $h$, computed with associated gene counts from the official HPO-gene-association release of 2024 \citep{exosim_hpo2024}.  This localizer incorporates the HPO hierarchy and gives greater weight if two patients share an infrequent term. 

Table~\ref{tab:exomiser-equal-total-budget} compares global CRC, two-envelope LCRC, and candidate-free AA-CRC. 
For each loss, AA-CRC learns loss-specific difficulty from HPO indicators. 
We use this learned conditioning class because a suitable fixed function class for HPO profiles is not readily specified a priori. 

For both losses, all three methods achieve mean empirical loss below $\alpha$. Compared with AA-CRC, LCRC attains smaller prediction sets at every reported quantile under FNR calibration and at all but the 5th percentile under GO calibration. Both LCRC and AA-CRC give adaptive-size prediction sets, in contrast to the nearly constant sizes of global CRC. This variation is consistent with query-adaptive calibration, which adjusts prediction-set sizes across heterogeneous phenotype profiles rather than applying a common threshold. Appendix~\ref{app:pheno} provides the table for the equal-calibration-size setting and additional experiment details. As the equal-calibration-size setting uses fewer labeled data than in the equal-total-budget setting, the prediction sets for LCRC are slightly larger, but still remain smaller than those of AA-CRC for most reported quantiles.

\begin{table}[htbp]
\centering
\caption{Phenotype-based gene prioritization under the equal-total-budget setting over 13 random holdouts.}
\label{tab:exomiser-equal-total-budget}
\small
\setlength{\tabcolsep}{10pt}
\renewcommand{\arraystretch}{1.05}

\begin{tabular}{
    @{}
    l
    S[table-format=1.4]
    S[table-format=3.0]
    S[table-format=3.1]
    S[table-format=3.0]
    S[table-format=3.0]
    S[table-format=4.1]
    @{}
}
\toprule
\multicolumn{1}{l}{\multirow{2}{*}{Method}}
& \multicolumn{1}{c}{\multirow{2}{*}{\shortstack{Mean empirical loss}}}
& \multicolumn{5}{c}{Prediction-set size} \\
\cmidrule(lr){3-7}
&
&
{$Q_{0.05}$}
& {$Q_{0.25}$}
& {$Q_{0.50}$}
& {$Q_{0.75}$}
& {$Q_{0.95}$} \\
\midrule

\multicolumn{7}{l}{\textit{FNR calibration ($\alpha=0.1$)}} \\[1pt]

Global CRC
& 0.0950
& 280
& 280
& 280
& 280
& 283 \\

LCRC
& 0.0944
& 28
& 68
& 128
& 194
& 342 \\

AA-CRC
& 0.0840
& 53
& 158
& 252
& 482
& 1291 \\

\midrule

\multicolumn{7}{l}{
\textit{GO distance-to-set loss calibration ($\alpha=0.1$)}
} \\[1pt]

Global CRC
& 0.0943
& 46
& 48
& 48
& 50
& 52 \\

LCRC
& 0.0897
& 11
& 24
& 36
& 45
& 102 \\

AA-CRC
& 0.0722
& 6
& 37.8
& 66
& 92
& 118.1 \\

\bottomrule
\end{tabular}
\end{table}

\newpage
\subsection{Protein-Family Retrieval}
\label{sec:protein}

Assigning a newly sequenced protein to a family helps understanding its
function. A \emph{query} protein is compared with a database of
annotated proteins, and a retrieved list of similar proteins provides evidence for its annotation. We aim to retain this evidence without returning the whole database which is uninformative, by controlling the fraction of family members missed. 

We use the data of
\citet{boger2025conformal}, comprising 1,864 proteins. Annotations are given by Pfam \citep{pfam2021}, with $a(u)$ denoting the ground-truth set of Pfam annotations associated with protein $u$. For each query $x$, the data list the $K=100{,}000$ highest-scoring proteins retrieved by the pretrained
Protein-Vec model\citep{proteinvec2023}.  
We denote these \emph{hits} by $u_{x,1},\ldots,u_{x,K}$, ordered by decreasing similarity score 
$S(x,u_{x,j})$. Both the model and the database are fixed independently of the queries.
\Cref{tab:protein-data} shows the record of one query.

\begin{table}[htbp]
\centering
\caption{Example record of one query. The match labels depend on the
query's own annotation $a(x)=\{\texttt{PF17652},\texttt{PF03639}\}$.}
\label{tab:protein-data}
\small
\setlength{\tabcolsep}{8pt}

\begin{tabular}{
    @{}
    r
    S[table-format=1.6]
    l
    c
    c
    @{}
}
\toprule
& \multicolumn{2}{c}{Retrieval output $R(x)$}
& \multicolumn{2}{c}{Response $Y$} \\
\cmidrule(lr){2-3}
\cmidrule(lr){4-5}

$j$
& \multicolumn{1}{c}{$S(x,u_{x,j})$}
& Pfam Annotations $a(u_{x,j})$
& Exact
& Partial \\
\midrule

1 & 0.999972 & \texttt{\{PF10645,PF17652,PF03639\}} & 0 & 1 \\
2 & 0.999970 & \texttt{\{PF17652,PF03639\}} & 1 & 1 \\
3 & 0.999966 & \texttt{\{PF17652,PF03639\}} & 1 & 1 \\
4 & 0.999928 & \texttt{\{PF01270\}} & 0 & 0 \\
5 & 0.999926 & \texttt{\{PF01532\}} & 0 & 0 \\
$\vdots$ & {$\vdots$} & $\vdots$ & $\vdots$ & $\vdots$ \\
100{,}000 & 0.999803 & $\cdots$ & $\cdots$ & $\cdots$ \\

\bottomrule
\end{tabular}
\end{table}

The covariate $X$ is the query protein, represented by its retrieval output
\[
  R(X)=(S(X,u_{X,j}),a(u_{X,j}))_{j=1}^{K}.
\]
We define matches by comparing each retrieved protein's annotation set with the query's ground-truth annotation $A=a(X)$. An exact match, which we call a \emph{family member}, has precisely the same set of Pfam labels as the query, whereas a partial match shares at least one label with it. 
The corresponding response sets are 
\begin{align*}
 Y^{\mathrm{ex}}&=\{u_{X,j}:a(u_{X,j})=A\},\\
 Y^{\mathrm{pa}}&=\{u_{X,j}:a(u_{X,j})\cap A\neq\varnothing\}.
\end{align*}
We retain 1,712 queries with nonempty $Y^{\mathrm{ex}}$ and
$Y^{\mathrm{pa}}$. 
The nested prediction sets are the top-$\lambda$ retrieval lists:
\[
 C_{\lambda}(x)=\{u_{x,j}:1\leq j\leq\lambda\},
\]
with ties in the stored order. 
We use the false-negative rate for each match criterion.
Writing $Y=(Y^{\mathrm{ex}},Y^{\mathrm{pa}})$, define
\begin{align*}
 L_{\mathrm{ex}}((x,Y),\lambda)
 &=\frac{|Y^{\mathrm{ex}}\setminus C_{\lambda}(x)|}{|Y^{\mathrm{ex}}|},\\
 L_{\mathrm{pa}}((x,Y),\lambda)
 &=\frac{|Y^{\mathrm{pa}}\setminus C_{\lambda}(x)|}{|Y^{\mathrm{pa}}|}.
\end{align*}
The exact-loss is the fraction of family members missed. The partial-loss considers relationships beyond exact annotation agreement, in the spirit of the GO loss of
Section~\ref{sec:exomiser}. Both losses lie in $[0,1]$, are non-increasing in $\lambda$, and vanish at $\lambda=K$. 

Queries from the same family would retrieve proteins with similar annotations. We therefore construct a retrieval-based profile for each query. Let $\mathcal P$ denote the set of Pfam annotations. For a query $x$ and a Pfam label $f\in\mathcal P$, define
$ p_f(x)=\sum_{j=1}^{100}\one\{f\in a(u_{x,j})\}$ the number of its top $100$ hits annotated with $f$. 
For the profile vectors $p(x)=(p_f(x))_{f\in\mathcal P}\in \{0,1,\ldots,100\}^{|\mathcal P|}$, let $s(X_i,X_j)$ denote the cosine similarity between the profiles of two queries\begin{equation*}
s(X_i,X_j)
=
\frac{p(X_i)^\top p(X_j)}
{\|p(X_i)\|_2\,\|p(X_j)\|_2}.
\end{equation*} 
We define the localizer as 
\[
H_{ij}=
\begin{cases}
\varepsilon+
\mathbf 1\{s(X_i,X_j)\ge s_0\}\,s(X_i,X_j),
& i\ne j,\\
c_{\mathrm{self}},
& i=j,
\end{cases}
\]
where $\varepsilon=c_{\mathrm{floor}}/n=1/n$ and $s_0=0.1$, with $n$ denoting the calibration sample size.
The floor $\varepsilon$ assigns a small positive weight to every off-diagonal query, so queries without sufficiently similar
neighbors automatically fall back to nearly global calibration. The small diagonal limits the influence of the center's own observation, as motivated by \eqref{eq:self-mass}. The
localizer uses the retrieval outputs only and is permutation equivariant.  

Table~\ref{tab:protein-equal-total-budget} compares global CRC, two-envelope LCRC, and candidate-free RF AA-CRC. AA-CRC learns loss-specific
difficulty from response-free features of the retrieval output.
For both losses, all three methods keep the mean empirical loss below $\alpha$ while LCRC stays closer to $\alpha$ than AA-CRC. 
LCRC produces smaller prediction sets than AA-CRC at every reported quantile for both exact- and partial-match losses. Appendix~\ref{app:protein} reports results for the equal-calibration-size setting and additional experiment details. 

\begin{table}[htbp]
\centering
\caption{Protein-family retrieval with Protein-Vec under the equal-total-budget setting over 10 random holdouts.}
\label{tab:protein-equal-total-budget}
\small
\setlength{\tabcolsep}{10pt}
\renewcommand{\arraystretch}{1.0}

\begin{tabular}{
    @{}
    l
    S[table-format=1.4]
    S[table-format=4.0]
    S[table-format=4.0]
    S[table-format=4.0]
    S[table-format=4.0]
    S[table-format=5.0]
    @{}
}
\toprule
\multicolumn{1}{l}{\multirow{2}{*}{Method}}
& \multicolumn{1}{c}{\multirow{2}{*}{\shortstack{Mean empirical loss}}}
& \multicolumn{5}{c}{Prediction-set size} \\
\cmidrule(lr){3-7}
&
&
{$Q_{0.05}$}
& {$Q_{0.25}$}
& {$Q_{0.50}$}
& {$Q_{0.75}$}
& {$Q_{0.95}$} \\
\midrule

\multicolumn{7}{l}{\textit{Exact-match FNR calibration ($\alpha=0.1$)}} \\[1pt]

Global CRC
& 0.0973 & 876 & 907 & 907 & 939 & 972 \\

LCRC
& 0.0917 & 68 & 268 & 567 & 1042 & 2579 \\

AA-CRC
& 0.0735 & 421 & 789 & 1285 & 1758 & 5858 \\

\midrule

\multicolumn{7}{l}{\textit{Partial-match FNR calibration ($\alpha=0.1$)}} \\[1pt]

Global CRC
& 0.0990 & 2092 & 2166 & 2166 & 2166 & 2323 \\

LCRC
& 0.0985 & 183 & 686 & 1377 & 2490 & 11942 \\

AA-CRC
& 0.0865 & 1079 & 1774 & 3783 & 7021 & 13517 \\

\bottomrule
\end{tabular}
\end{table}

\newpage
\section{Conclusion}
We introduce \emph{localized conformal risk control} (LCRC), which extends the center-symmetrized localization of \citet{guan2023lcp} from $0$-$1$ miscoverage to bounded losses that are monotone in a nested prediction-set parameter.
The candidate-completed construction attains finite-sample marginal risk control (Theorem~\ref{thm:cc-main}), and the two-envelope rule retains this guarantee without traversing the response space (Theorem~\ref{thm:env-main}).
Under consistency of the empirical local-risk estimator for the true conditional risk and regularity conditions, both procedures are asymptotically conditionally exact at each fixed query covariate (Theorem~\ref{thm:exactness-main}). 

Simulations on synthetic data show that LCRC concentrates the achieved true-conditional-risk around $\alpha$ tightly. In both real-world applications, domain-specific localizers produce query-adaptive prediction sets that are smaller than those of AA-CRC at most reported quantiles while achieving the target risk $\alpha$.

Several questions remain. In the two-envelope rule, when only a few calibration points are similar to the test covariate, the large test-center self-weight can make the deployed threshold conservative. Equation~\eqref{eq:self-mass} suggests fixing self-weight in advance, but whether such adjustments can actually reduce conservativeness remains open. More broadly, it would be useful to develop localizers that adapt to the available calibration data and the test query, balancing local effective sample size against approximation error.

\newpage
\bibliography{references}

\clearpage
\appendix
\section*{Appendices}

\section{Finite-Sample Details}
\label{app:finite-sample}

This section records the boundary and symmetry arguments used in the finite-sample results.

\subsection{Attainment, feasibility, and monotonicity}

\begin{lemma}[Attainment of an inner infimum]
\label{lem:inner-app}
Let $f:\Lambda\to\mathbb R$ be non-increasing and right-continuous. If $\{\lambda:f(\lambda)\leq\beta\}$ is nonempty, then
\[
  \lambda_\beta=\inf\{\lambda\in\Lambda:f(\lambda)\leq\beta\}
\]
belongs to that set.
\end{lemma}

\begin{proof}
Choose feasible $\lambda_m\downarrow\lambda_\beta$. Right-continuity gives $f(\lambda_\beta)=\lim_m f(\lambda_m)\leq\beta$.
\end{proof}

\begin{lemma}[Monotonicity and boundary closure]
\label{lem:outer-app}
For fixed $i,y$, $\widehat\lambda_i^y(\beta)$ is non-increasing in $\beta$ on its domain, and $A_y(\beta)$ is non-decreasing. Moreover, the feasible-side boundary in \eqref{eq:boundary-main} satisfies
\[
  \frac1N\sum_{i=1}^NL_i^y(\lambda_i^\circ(y))\leq\alpha.
\]
\end{lemma}

\begin{proof}
If $\beta_1\leq\beta_2$, every threshold feasible for $\beta_1$ is feasible for $\beta_2$, so the infimum at $\beta_2$ cannot be larger. Lowering the threshold can only increase a non-increasing loss, proving monotonicity of $A_y$.

Choose $\beta_m\in\calF_y$ increasing to $\sup\calF_y$ (eventually constant if the maximum exists). Then $\widehat\lambda_i^y(\beta_m)\downarrow\lambda_i^\circ(y)$. Right-continuity gives
\[
 L_i^y(\widehat\lambda_i^y(\beta_m))
 \longrightarrow L_i^y(\lambda_i^\circ(y)).
\]
Every average at $\beta_m$ is at most $\alpha$, and the sum has finitely many terms.
\end{proof}

\begin{lemma}[Exchangeable equivariant averaging]
\label{lem:eqavg-app}
Let $Z_{1:N}$ be exchangeable, and suppose $(R_1,\ldots,R_N)$ is a measurable, integrable permutation-equivariant vector. Then
\[
  \E[R_N]=\E\left[\frac1N\sum_{i=1}^NR_i\right].
\]
\end{lemma}

\begin{proof}
Exchangeability and equivariance give identical marginal distributions for all $R_i$. Average their expectations.
\end{proof}

\subsection{Proof of Theorem~\ref{thm:cc-main}}
\begin{proof}
Evaluate the candidate construction at $y=Y_N$. Then $Z_i^{Y_N}=Z_i$. Let
\[
  \lambda_i^\circ=\lambda_i^\circ(Y_N),
  \qquad R_i=L(Z_i,\lambda_i^\circ).
\]
By \cref{lem:outer-app}, $N^{-1}\sum_iR_i\leq\alpha$.

It remains to verify equivariance. At the true candidate, for each fixed $\beta$, the vector of curves
\[
  \left(\lambda\mapsto\sum_{j=1}^Nw_{ij}L(Z_j,\lambda)\right)_{i=1}^N
\]
relabels equivariantly because the weight array does. Therefore the inner-threshold vector and the vector of realized center losses relabel equivariantly. Their average is permutation invariant, so the common feasible set is invariant. Taking the componentwise infimum over that same invariant feasible set preserves equivariance. Hence $(R_i)_{i=1}^N$ is permutation equivariant. By \cref{lem:eqavg-app},
\[
  \E[L(Z_N,\lambda_N^\circ)]
  =\E\left[\frac1N\sum_iR_i\right]\leq\alpha.
\]
The deployment satisfies $\widehat\lambda_*\geq\lambda_N^\circ(Y_N)$, and monotonicity of $L$ yields
$L(Z_N,\widehat\lambda_*)\leq L(Z_N,\lambda_N^\circ)$.
\end{proof}

\section{Envelope Proofs}
\label{app:envelope}

\subsection{Key Inequalities}
\begin{lemma}
\label{lem:sandwich-main}
For all $y\in\calY$, $i\in\{1,\ldots,N\}$, and $\beta\in\calD_{\ENV}$,
\begin{equation}
  \widehat\lambda_i^-(\beta)
  \leq\widehat\lambda_i^y(\beta)
  \leq\widehat\lambda_i^+(\beta),
  \hspace{5pt}
  A_y(\beta)\leq U_{\ENV}(\beta)
  \label{eq:sandwich-main}
\end{equation}
\end{lemma}

\begin{proof}
For every $\lambda$,
\[
 r_i(\lambda)+w_{iN}\underline q(\lambda)
 \leq r_i(\lambda)+w_{iN}q_y(\lambda)
 \leq r_i(\lambda)+w_{iN}\overline q(\lambda).
\]
The upper-envelope feasible set is therefore contained in the candidate-completed feasible set, which is contained in the lower-envelope feasible set. Taking infima gives the threshold sandwich.

For $i\leq n$, $\widehat\lambda_i^-(\beta)\leq\widehat\lambda_i^y(\beta)$ and monotonicity of $L_i$ imply
\[
  L_i(\widehat\lambda_i^y(\beta))
  \leq L_i(\widehat\lambda_i^-(\beta)).
\]
For the test term,
\[
 q_y(\widehat\lambda_N^y(\beta))
 \leq \overline q(\widehat\lambda_N^y(\beta))
 \leq \overline q(\widehat\lambda_N^-(\beta)),
\]
where the second inequality again uses monotonicity and the threshold ordering. Averaging proves $A_y(\beta)\leq U_{\ENV}(\beta)$.
\end{proof}

\subsection{Proof of Theorem~\ref{thm:env-main}}
\begin{proof}
Fix $y\in\calY$. For every $\beta\in\calF_{\ENV}$, \cref{lem:sandwich-main} gives
$A_y(\beta)\leq U_{\ENV}(\beta)\leq\alpha$, and $\beta\in\calD_{\ENV}$ makes every candidate-completed inner problem well defined. Hence $\calF_{\ENV}\subseteq\calF_y$; in particular, $\calF_y\neq\varnothing$.
Using the threshold ordering $\widehat\lambda_N^y(\beta)\leq\widehat\lambda_N^+(\beta)$ of \cref{lem:sandwich-main}, then this inclusion, and finally the definition \eqref{eq:boundary-main},
\[
 \widehat\lambda_{\ENV}
 =\inf_{\beta\in\calF_{\ENV}}\widehat\lambda_N^+(\beta)
 \geq\inf_{\beta\in\calF_{\ENV}}\widehat\lambda_N^y(\beta)
 \geq\inf_{\beta\in\calF_y}\widehat\lambda_N^y(\beta)
 =\lambda_N^\circ(y).
\]
Since $y\in\calY$ was arbitrary, $\widehat\lambda_{\ENV}\geq\sup_y\lambda_N^\circ(y)=\widehat\lambda_*$, which is the first claim.
In particular, $\widehat\lambda_{\ENV}\geq\lambda_N^\circ(Y_N)$, so monotonicity of the loss gives $L(Z_N,\widehat\lambda_{\ENV})\leq L(Z_N,\lambda_N^\circ(Y_N))$.
Because every $\calF_y$ is nonempty, the proof of \cref{thm:cc-main} applies and shows $\E[L(Z_N,\lambda_N^\circ(Y_N))]\leq\alpha$. Hence $\E[L(Z_N,\widehat\lambda_{\ENV})]\leq\alpha$.
\end{proof}

\section{Technical measurability conditions}
\label{app:measurability}

The following measurability conditions are standing assumptions
for our results and are not repeated in individual theorem
statements. All constructions are considered conditional on the
independent training data, with fitted components treated as fixed.
Let $(\calX,\mathcal A_X)$ and $(\calY,\mathcal A_Y)$ denote the
covariate and response spaces, and retain the compact parameter
interval $\Lambda=[\lambda_{\min},\lambda_{\max}]$.
Write $\mathsf D=(Z_{1:n},X_N)$ for the observed data, equipped
with the corresponding product $\sigma$-algebra.

We assume that
\[
  (x,y,\lambda)\longmapsto
  L((x,y),\lambda)=\ell(C_\lambda(x),y)
\]
is jointly measurable with respect to
$\mathcal A_X\otimes\mathcal A_Y\otimes\mathcal B(\Lambda)$.
The localizer entries and normalized weights are measurable
functions of the covariates. The lower and upper envelopes are
jointly measurable in the observed data and $\lambda$.

The scalar inner inversions admit a countable representation.
Specifically, let
\[
  Q_\Lambda
  =(\mathbb Q\cap\Lambda)
    \cup\{\lambda_{\min},\lambda_{\max}\}.
\]
If $\widehat R(\lambda;\theta)$ is jointly measurable in its
arguments and non-increasing in $\lambda$, then, whenever the
feasible set is nonempty,
\[
  \inf\{\lambda\in\Lambda:
          \widehat R(\lambda;\theta)\leq\beta\}
  =
  \inf\{q\in Q_\Lambda:
          \widehat R(q;\theta)\leq\beta\}.
\]
Here $\theta$ collects the data and any candidate arguments.
Thus the inner inverse is jointly measurable in $(\theta,\beta)$
on its feasible domain. The right-continuity assumed in the
main text ensures attainment of the infimum. 

For the subsequent calibration and deployment steps, we assume
that the feasible-side candidate thresholds
\[
  (\mathsf D,y)\longmapsto\lambda_i^\circ(\mathsf D,y),
  \qquad i=1,\ldots,N,
\]
are jointly measurable, and that the deployed thresholds are measurable functions
of the observed data. In particular, when the least
candidate-completed deployment is used, we require
\[
  \mathsf D\longmapsto
  \widehat\lambda^{\CC}(\mathsf D)
  =\sup_{y\in\calY}\lambda_N^\circ(\mathsf D,y)
\]
to be measurable. We likewise assume measurability of all
uniform suprema appearing in the asymptotic assumptions,
proofs, and conclusions, including the local-risk errors.

For finite or countable $\calY$, candidate suprema are
measurable whenever their candidate-indexed values are
measurable. For an uncountable candidate space, one
sufficient condition for measurability of the least
deployment is that $\calY$ be a compact metric space with
its Borel $\sigma$-algebra and that
$y\mapsto\lambda_N^\circ(\mathsf D,y)$ be continuous
for every $\mathsf D$.
The supremum then agrees with the supremum over a fixed
countable dense subset of $\calY$.
More generally, any displayed supremum is measurable if
it admits a representation over a fixed countable index
set with measurable indexed values.

For the conditional-risk results, fix a measurable
probability kernel $P(dy\mid x)$ representing the conditional
law of $Y$ given $X$. Such a kernel exists, in particular,
when the covariate and response spaces are standard Borel.
Then
\[
  r_x(\lambda)
  =\int_{\calY}L((x,y),\lambda)\,P(dy\mid x)
\]
is jointly measurable in $(x,\lambda)$.
All pointwise conditional statements refer to this fixed
version of the conditional law.
The population level selectors used in the asymptotic
analysis are covered by the same countable-inversion
argument.

Under these standing conditions, the selected thresholds,
evaluated losses, conditional risks, and uniform error
quantities used in our guarantees are measurable.

\section{Counterexample to Naive Upper Padding}
\label{app:counterexample}

We show that replacing the unknown test loss curve by the constant upper
bound $B$ in both the localized inner problems and the outer certificate
need not control marginal risk. The example uses a fixed pairwise
localizer and an exchangeable sample.

\paragraph{Losses and sampling distribution}
Let $N=3$, $B=1$, $\alpha=7/20$, and $\Lambda=[0,1]$.
Fix three distinct covariates $x^1,x^2,x^3$, take
$\calY=\{1,2,3\}$, and write $z^r=(x^r,r)$ for $r=1,2,3$.
Set
\[
  (c_1,c_2,c_3)=\left(\frac9{10},\frac15,\frac9{10}\right),
  \qquad
  L(z^r,\lambda)=c_r\one\{\lambda<1\}.
\]
These losses are bounded, non-increasing, and right-continuous on
$\Lambda$, and vanish at $\lambda=1$.
They can be realized by the nested family
$C_\lambda(x)=\varnothing$ for $\lambda<1$ and
$C_1(x)=\calY$, with loss
$\ell(C,y)=c_y\one\{y\notin C\}$.

Let $\Pi$ be uniform over the six permutations of $\{1,2,3\}$ and set
$Z_i=z^{\Pi(i)}$ for $i=1,2,3$.
Then $Z_{1:3}$ is jointly exchangeable, although not independent.
Array index $N=3$ is the test index, and its observation type
$r=\Pi(3)$ is uniform over $\{1,2,3\}$.

\paragraph{Localizer}
Define a fixed pairwise localizer on the three covariate values by
\[
  \bigl(H(x^i,x^j)\bigr)_{i,j=1}^3
  =
  \begin{pmatrix}
    1&7/10&1/10\\
    7/10&1&1\\
    1/10&1&1
  \end{pmatrix}.
\]
Its row-normalized weight matrix, indexed by observation type, is
\[
  W=(w_{ij})_{i,j=1}^3
  =
  \begin{pmatrix}
    5/9&7/18&1/18\\
    7/27&10/27&10/27\\
    1/21&10/21&10/21
  \end{pmatrix}.
\]
For the permuted sample, the actual weight at array indices $(i,j)$ is
$w_{\Pi(i),\Pi(j)}$; hence the weight construction is permutation
equivariant. In the calculations that follow, indices refer to
observation types. Conditional on test type $r$, the observed
calibration types are exactly $\{1,2,3\}\setminus\{r\}$, and their
ordering does not affect the calculation.

\paragraph{The naive padded rule}
For test type $r$, replace its unknown loss curve by $B=1$ at every
center. The resulting padded local risk is the function
\begin{equation}
  \widehat r_i^{B,(r)}(\lambda)
  =\sum_{j\neq r}w_{ij}L(z^j,\lambda)+w_{ir}B
  =w_{ir}+\one\{\lambda<1\}\sum_{j\neq r}w_{ij}c_j.
  \label{eq:naive-padded-risk-app}
\end{equation}
Write
\[
  a_i^{(r)}
  :=\widehat r_i^{B,(r)}(0)
  =\sum_{j\neq r}w_{ij}c_j+w_{ir}.
\]
The padded risk equals $a_i^{(r)}$ for
$0\leq\lambda<1$ and equals $w_{ir}$ at $\lambda=1$.
In particular, constant padding remains positive at the terminal
parameter even though every true loss vanishes there.

For $\beta\in[0,1]$, define the inner threshold, whenever feasible, by
\[
  \widehat\lambda_i^{B,(r)}(\beta)
  =\inf\{\lambda\in[0,1]:
          \widehat r_i^{B,(r)}(\lambda)\leq\beta\}.
\]
Equation~\eqref{eq:naive-padded-risk-app} gives
\begin{equation}
  \widehat\lambda_i^{B,(r)}(\beta)
  =
  \begin{cases}
    1,&w_{ir}\leq\beta<a_i^{(r)},\\
    0,&a_i^{(r)}\leq\beta\leq1,
  \end{cases}
  \label{eq:naive-inner-app}
\end{equation}
and the inner problem is infeasible when $\beta<w_{ir}$.
Consequently, the common inner domain is
\[
  \mathcal D_B^{(r)}=[d_r,1],
  \qquad d_r:=\max_{1\leq i\leq3}w_{ir}.
\]

The same shortcut replaces the unknown realized test-center loss in
the outer average by $B$. Its certificate is therefore
\begin{align}
  A_B^{(r)}(\beta)
  &=\frac13\left[
      \sum_{i\neq r}
      L\bigl(z^i,\widehat\lambda_i^{B,(r)}(\beta)\bigr)+1
    \right]\notag\\
  &=\frac13\left[
      1+\sum_{i\neq r}c_i\one\{\beta\geq a_i^{(r)}\}
    \right],
    \qquad \beta\in\mathcal D_B^{(r)}.
  \label{eq:naive-certificate-app}
\end{align}
Define
\[
  \mathcal F_B^{(r)}
  :=\{\beta\in\mathcal D_B^{(r)}:A_B^{(r)}(\beta)\leq\alpha\}.
\]
When this set is nonempty, use the same feasible-side convention as
in the main construction:
\begin{equation}
  \beta_{B,r}^{\star}:=\sup\mathcal F_B^{(r)},
  \qquad
  \widehat\lambda_B^{(r)}
  :=\inf_{\beta\in\mathcal F_B^{(r)}}
       \widehat\lambda_r^{B,(r)}(\beta).
  \label{eq:naive-deployment-app}
\end{equation}

\paragraph{Feasible sets and deployment}
Since
\[
  \frac13<\frac7{20}<\frac{1+\min_i c_i}{3}=\frac25,
\]
the certificate is feasible if and only if both observed
calibration-center losses are zero. Hence, whenever the interval is
nonempty,
\[
  \mathcal F_B^{(r)}
  =\left[d_r,\min_{i\neq r}a_i^{(r)}\right),
  \qquad
  \beta_{B,r}^{\star}=\min_{i\neq r}a_i^{(r)}.
\]
Direct calculation gives the following matrix of breakpoints, with
rows indexed by center type $i$ and columns by test type $r$:
\[
  \bigl(a_i^{(r)}\bigr)_{i,r=1}^3
  =
  \begin{pmatrix}
    41/60&169/180&19/30\\
    2/3&253/270&61/90\\
    4/7&199/210&43/70
  \end{pmatrix}.
\]
The resulting domains, boundaries, and deployments are
\begin{center}
\begin{tabular}{@{}cccccc@{}}
\toprule
Test type $r$
& $d_r$
& $a_r^{(r)}$
& $\beta_{B,r}^{\star}$
& $\widehat\lambda_B^{(r)}$
& $L(z^r,\widehat\lambda_B^{(r)})$\\
\midrule
$1$ & $5/9$ & $41/60$ & $4/7$     & $1$ & $0$\\
$2$ & $10/21$ & $253/270$ & $169/180$ & $0$ & $1/5$\\
$3$ & $10/21$ & $43/70$ & $19/30$  & $0$ & $9/10$\\
\bottomrule
\end{tabular}
\end{center}
In every row $d_r<\beta_{B,r}^{\star}$, so the feasible set is nonempty.
Equation~\eqref{eq:naive-inner-app} shows that the deployed threshold
is zero precisely when $a_r^{(r)}<\beta_{B,r}^{\star}$; otherwise it is
one. In particular, for test type $3$,
\[
  a_3^{(3)}=\frac{43}{70}<\frac{19}{30}
  =\beta_{B,3}^{\star}.
\]
Thus the test-center threshold has already dropped to zero while
both calibration-center losses remain zero and the certificate
remains $1/3$.
At the boundary itself, a calibration-center loss of $9/10$
appears in each of the three cases, so
\[
  A_B^{(r)}(\beta_{B,r}^{\star})
  =\frac{1+9/10}{3}=\frac{19}{30}>\alpha.
\]
The boundaries are therefore infeasible; the reported deployments
are obtained from feasible tolerances below them.

\paragraph{Violation of marginal risk control}
Each test type occurs with probability $1/3$. Therefore the naive
padded rule has expected test loss
\[
  \E\!\left[L\bigl(Z_3,\widehat\lambda_B^{(\Pi(3))}\bigr)\right]
  =\frac13\left(0+\frac15+\frac9{10}\right)
  =\frac{11}{30}
  >\frac7{20}=\alpha.
\]

\section{Formal Reduction to Localized Conformal Prediction}
\label{app:lcp}

Suppose
\begin{align*}
 C_\lambda(x)&=\{y:V(x,y)\leq\lambda\},\\
 L((x,y),\lambda)&=\one\{V(x,y)>\lambda\}=\one\{y \notin C_\lambda(x)\}.
\end{align*}
and choose endpoints so that $\lambda_{\min}<V(x,y)\leq\lambda_{\max}$ for every candidate under consideration. For a distribution $F$ supported on $\Lambda$, define the lower quantile
\[
 Q_\Lambda(\gamma;F)=\inf\{\lambda\in\Lambda:F(({-\infty},\lambda])\geq\gamma\},
 \quad \gamma\in(0,1],
\]
and set $Q_\Lambda(0;F)=\lambda_{\min}$. 

For candidate $y$, define
\[
  V_j^y=V(Z_j^y),
  \qquad
  \widehat F_i^y=\sum_jw_{ij}\delta_{V_j^y}.
\]
The finite set of attainable weighted CDF levels is
\begin{equation}
 \Gamma_W=\left\{\sum_{j\in I}w_{ij}:\;
 \begin{array}{l}
 i=1,\ldots,N,\\[-1mm]
 I\subseteq\{1,\ldots,N\}
 \end{array}\right\}.
 \label{eq:gamma-set-app}
\end{equation}
and
\begin{equation}
 \gamma_*(y)=\min\left\{\gamma\in\Gamma_W:
 \mathcal A_y(\gamma)\geq1-\alpha\right\},
 \label{eq:gamma-star-app}
\end{equation}
where
\begin{equation}
 \mathcal A_y(\gamma)=\frac1N\sum_{i=1}^N
 \one\!\left\{V_i^y\leq Q_\Lambda(\gamma;\widehat F_i^y)\right\}.
 \label{eq:lcp-acceptance-app}
\end{equation}
The value $1$ is feasible and $0$ is not, so the immediate predecessor
$\gamma_-(y)=\max\{\gamma\in\Gamma_W:\gamma<\gamma_*(y)\}$ exists.

\begin{proposition}[Reduction to sample-splitting LCP]
\label{prop:lcp-app}
For every $i,y,\beta$,
\[
 \widehat\lambda_i^y(\beta)=Q_\Lambda(1-\beta;\widehat F_i^y).
\]
Moreover,
\[
 \sup\calF_y=1-\gamma_-(y),
 \qquad
 \lambda_i^\circ(y)=Q_\Lambda(\gamma_*(y);\widehat F_i^y).
\]
If
\[
 \widehat F_N^\infty=\sum_{j=1}^nw_{Nj}\delta_{V_j}+w_{NN}\delta_\infty,
\]
then
\begin{equation*}
 \{y:V(X_N,y)\leq \lambda_N^\circ(y)\}
 =\bigl\{y:\;V(X_N,y)\leq Q(\gamma_*(y);\widehat F_N^\infty)\bigr\}.
\end{equation*}
which is Guan's candidate-completed characterization of sample-splitting LCP.
\end{proposition}

\begin{proof}
For every threshold,
\[
 \sum_jw_{ij}L_j^y(\lambda)
 =1-\widehat F_i^y(({-\infty},\lambda]).
\]
Thus the inner risk constraint is equivalent to a weighted CDF constraint at level $1-\beta$, proving the quantile identity. The outer condition becomes average acceptance at least $1-\alpha$. Acceptance is non-decreasing in $\gamma=1-\beta$ and changes only at levels in $\Gamma_W$. By minimality of $\gamma_*$, the rule is infeasible at $\gamma_-$ and feasible at $\gamma_*$. No attainable level lies between them, so every rowwise quantile is constant on $(\gamma_-,\gamma_*]$. Hence the feasible $\gamma$ set is $(\gamma_-,1]$, its corresponding tolerance set has supremum $1-\gamma_-$, and the feasible-side threshold limit equals the quantile at $\gamma_*$.

Finally, for any finite $v$ and lower quantile,
\[
 v\leq Q(\gamma;F)\quad\Longleftrightarrow\quad F(({-\infty},v))<\gamma.
\]
At $v=V(X_N,y)$, the candidate-completed and infinity-padded distributions assign the same mass to $(-\infty,v)$. This proves the inversion identity. 
\end{proof}

\section{Asymptotic Conditional Theory}
\label{app:asymptotic}

We work in the fixed-query experiment of \cref{sec:conditional}
 and retain its terminal,
regularity, and measurability assumptions. In particular,
$L(z,\lambda_{\max})=0$ for every admissible $z$,
$w_{ii,n}>0$, and the envelope method uses
$\overline q_n(\lambda_{\max})=0$. 

\subsection{Terminal feasibility and population risk levels}

Every candidate-completed local risk curve vanishes at $\lambda_{\max}$.
The envelope curves do as well, because
$0\leq\underline q_n(\lambda_{\max})
\leq\overline q_n(\lambda_{\max})=0$.
Thus all inner problems are defined for every $\beta\in[0,B]$.
At $\beta=0$, attainment and positive self-weights imply
\[
  0\leq w_{ii,n}L_i^y\bigl(\widehat\lambda_{i,n}^y(0)\bigr)
  \leq\widehat r_{i,n}^y\bigl(\widehat\lambda_{i,n}^y(0)\bigr)
  \leq0.
\]
Consequently, $A_{n,y}(0)=0$ for every candidate. Applying the same
argument to the lower-envelope curve at each calibration center gives
$L_i(\widehat\lambda_{i,n}^-(0))=0$ for $i\leq n$, so
\[
  U_{\ENV,n}(0)
  =\frac1N\overline q_n\bigl(\widehat\lambda_{N,n}^-(0)\bigr)
  \leq\frac BN.
\]
Hence candidate feasibility holds for every sample, and envelope
feasibility holds for every sample whenever $N\alpha\geq B$.
The latter condition holds for all sufficiently large $n$.

Write
\[
  \mathcal I_+=[\alpha-2\tau,\alpha+2\tau],
  \qquad \mathcal I=[\alpha-\tau,\alpha+\tau].
\]
For $\gamma\in\mathcal I_+$, the population inverse
$\lambda_\gamma(x)=\inf\{\lambda\in\Lambda:r_x(\lambda)\leq\gamma\}$
is attained. The lower-endpoint margin, terminal zero risk, and
continuity imply
\begin{equation}
  r_x\bigl(\lambda_\gamma(x)\bigr)=\gamma.
  \label{eq:population-risk-level-app}
\end{equation}
Indeed, the inverse is strictly above $\lambda_{\min}$; approaching it
from below gives risk at least $\gamma$, whereas feasibility gives risk
at most $\gamma$. 

\subsection{A generic risk-space calibration lemma}

\begin{lemma}[Continuous risk-space calibration]
\label{lem:riskspace-app}
For each $n$, let $\mathcal A_n$ be a nonempty index set and let
$\widetilde r_{i,n}^a:\Lambda\to[0,B]$, $a\in\mathcal A_n$, be
measurable, non-increasing, and right-continuous, with
$\widetilde r_{i,n}^a(\lambda_{\max})=0$.
Define
\begin{align*}
  \widetilde\lambda_{i,n}^a(\beta)
  &=\inf\{\lambda\in\Lambda:
            \widetilde r_{i,n}^a(\lambda)\leq\beta\},\qquad \beta\in[0,B],\\
  \varepsilon_{i,n}
  &=\sup_{a\in\mathcal A_n}\sup_{\lambda\in\Lambda}
    |\widetilde r_{i,n}^a(\lambda)-r_{X_i}(\lambda)|.
\end{align*}
Suppose
\[
  \varepsilon_{N,n}\pto0,
  \qquad
  \overline\varepsilon_n:=\frac1n\sum_{i=1}^n\varepsilon_{i,n}\pto0.
\]
Then
\begin{equation}
  \sup_{a\in\mathcal A_n}\sup_{\beta\in\mathcal I}
  |r_{x_0}(\widetilde\lambda_{N,n}^a(\beta))-\beta|\pto0.
  \label{eq:riskspace-test-app}
\end{equation}
Furthermore, for any measurable $\xi_n^a(\beta)\in[0,B]$, set
\[
  \widetilde A_n^a(\beta)
  =\frac1N\left[
    \sum_{i=1}^nL\bigl(Z_i,\widetilde\lambda_{i,n}^a(\beta)\bigr)
    +\xi_n^a(\beta)\right].
\]
Then
\begin{equation}
  \sup_{a\in\mathcal A_n}\sup_{\beta\in\mathcal I}
  |\widetilde A_n^a(\beta)-\beta|\pto0.
  \label{eq:riskspace-outer-app}
\end{equation}
\end{lemma}

\begin{proof}
The terminal condition makes every inner feasible set nonempty, and
right-continuity makes its infimum feasible. Fix $a,i,\beta$, with
$\beta\in\mathcal I$, and abbreviate
$\widetilde\lambda=\widetilde\lambda_{i,n}^a(\beta)$ and
$\varepsilon=\varepsilon_{i,n}$. Feasibility gives
\[
  r_{X_i}(\widetilde\lambda)
  \leq\widetilde r_{i,n}^a(\widetilde\lambda)+\varepsilon
  \leq\beta+\varepsilon.
\]
If $\varepsilon<\tau$, the lower-endpoint margin implies
$\widetilde r_{i,n}^a(\lambda_{\min})>\beta$, hence
$\widetilde\lambda>\lambda_{\min}$.
Every $u\in\Lambda$ with $u<\widetilde\lambda$ is empirically infeasible,
so
\[
  r_{X_i}(u)\geq\widetilde r_{i,n}^a(u)-\varepsilon
  >\beta-\varepsilon.
\]
Letting $u\uparrow\widetilde\lambda$ and using continuity yields
\begin{equation}
  |r_{X_i}(\widetilde\lambda)-\beta|\leq\varepsilon.
  \label{eq:inner-risk-app}
\end{equation}
This bound is uniform in $a$ and $\beta\in\mathcal I$.
At the test center, it proves \eqref{eq:riskspace-test-app} on
$\{\varepsilon_{N,n}<\tau\}$, whose probability tends to one.

For the outer average, introduce the fixed loss class
\[
  f_\gamma(x,y)=L\bigl((x,y),\lambda_\gamma(x)\bigr),
  \qquad \gamma\in\mathcal I_+.
\]
It is measurable, bounded by $B$, and pointwise non-decreasing in
$\gamma$. Equation~\eqref{eq:population-risk-level-app} gives
$\E f_\gamma(Z)=\gamma$.
For a finite partition of $\mathcal I_+$ with mesh at most $\delta$,
monotone interpolation implies
\[
  u_n:=\sup_{\gamma\in\mathcal I_+}
    \left|\frac1n\sum_{i=1}^nf_\gamma(Z_i)-\gamma\right|
  \leq
  \max_{\gamma\text{ in the partition}}
    \left|\frac1n\sum_{i=1}^nf_\gamma(Z_i)-\gamma\right|+\delta.
\]
The ordinary law of large numbers applies to the finitely many partition
points. Letting $n\to\infty$ and then $\delta\downarrow0$ gives
$u_n\pto0$.

Fix $s\in(0,\tau)$. At a calibration center with
$\varepsilon_{i,n}<s$, uniformly in $a$ and $\beta\in\mathcal I$,
\begin{equation}
  \lambda_{\beta+s}(X_i)
  \leq\widetilde\lambda_{i,n}^a(\beta)
  \leq\lambda_{\beta-s}(X_i).
  \label{eq:oracle-threshold-sandwich-app}
\end{equation}
For the first inequality, empirical feasibility implies that the
population risk at $\widetilde\lambda_{i,n}^a(\beta)$ is at most
$\beta+\varepsilon_{i,n}<\beta+s$.
For the second, the empirical risk at $\lambda_{\beta-s}(X_i)$ is at
most $\beta-s+\varepsilon_{i,n}<\beta$, so that population threshold
is empirically feasible.
Monotonicity of the original loss therefore gives
\[
  f_{\beta-s}(Z_i)
  \leq L\bigl(Z_i,\widetilde\lambda_{i,n}^a(\beta)\bigr)
  \leq f_{\beta+s}(Z_i).
\]
The fraction of remaining calibration centers is at most
$\overline\varepsilon_n/s$.
Their losses are bounded by $B$, so
\[
  \sup_a\sup_{\beta\in\mathcal I}
  \left|\frac1n\sum_{i=1}^n
    L\bigl(Z_i,\widetilde\lambda_{i,n}^a(\beta)\bigr)-\beta\right|
  \leq s+u_n+\frac{B\overline\varepsilon_n}{s}.
\]
Since $\xi_n^a(\beta),\beta\in[0,B]$,
\begin{equation}
  \sup_a\sup_{\beta\in\mathcal I}
  |\widetilde A_n^a(\beta)-\beta|
  \leq s+u_n+\frac{B\overline\varepsilon_n}{s}+\frac BN.
  \label{eq:outer-riskspace-bound-app}
\end{equation}
Let $n\to\infty$ for fixed $s$, then let $s\downarrow0$.
This proves \eqref{eq:riskspace-outer-app}.
\end{proof}

\subsection{Feasible-side boundaries}

\begin{lemma}[Continuous feasible boundary]
\label{lem:boundary-app}
For $a\in\mathcal A_n$, let
$\widetilde A_n^a:[0,B]\to[0,B]$ be non-decreasing and let
$t_n^a:[0,B]\to\Lambda$ be non-increasing. Suppose
\begin{align*}
  \kappa_n&:=\sup_a\sup_{\beta\in\mathcal I}
            |\widetilde A_n^a(\beta)-\beta|\pto0,\\
  \psi_n&:=\sup_a\sup_{\beta\in\mathcal I}
            |r_{x_0}(t_n^a(\beta))-\beta|\pto0.
\end{align*}
Define
\[
  \widetilde{\cal F}_n^a
  =\{\beta\in[0,B]:\widetilde A_n^a(\beta)\leq\alpha\}.
\]
When this set is nonempty, set
\[
  \widetilde\beta_n(a)=\sup\widetilde{\cal F}_n^a,
  \qquad
  t_n^{a,\circ}=\inf_{\beta\in\widetilde{\cal F}_n^a}t_n^a(\beta).
\]
On the empty-set event, define these quantities to be $0$ and
$\lambda_{\max}$, respectively.
Then all the feasible sets are simultaneously nonempty with probability
tending to one, and
\[
  \sup_a|\widetilde\beta_n(a)-\alpha|\pto0,
  \qquad
  \sup_a|r_{x_0}(t_n^{a,\circ})-\alpha|\pto0.
\]
\end{lemma}

\begin{proof}
On the event $\kappa_n<\tau/2$, the tolerance $\alpha-\tau/2$ is feasible
and $\alpha+\tau/2$ is infeasible, uniformly in $a$.
Monotonicity places every upper feasible boundary inside $\mathcal I$.
Moreover, $\alpha-\kappa_n$ is feasible, and any feasible tolerance in
$\mathcal I$ is at most $\alpha+\kappa_n$. Therefore
\[
  \sup_a|\widetilde\beta_n(a)-\alpha|\leq \kappa_n.
\]
For each $a$, choose feasible $\beta_k$ increasing to
$\widetilde\beta_n(a)$, taking an eventually constant sequence if the
maximum is attained. These tolerances lie in $\mathcal I$ eventually,
and monotonicity gives $t_n^a(\beta_k)\downarrow t_n^{a,\circ}$.
By continuity of $r_{x_0}$ and the definition of $\psi_n$,
\[
  |r_{x_0}(t_n^{a,\circ})-\widetilde\beta_n(a)|\leq \psi_n.
\]
Thus, on $\{\kappa_n<\tau/2\}$,
\[
  \sup_a|r_{x_0}(t_n^{a,\circ})-\alpha|\leq \kappa_n+\psi_n.
\]
Both conclusions follow. 
\end{proof}

\subsection{Proof of conditional exactness}
 
Both parts of \cref{thm:exactness-main} apply
\cref{lem:riskspace-app,lem:boundary-app}; they differ only in the index
set $\mathcal A_n$ and the curves attached to each index. Under terminal
zero loss every inner domain is $[0,B]$, so the feasible sets of
\cref{lem:boundary-app} coincide with those of the procedures.
 
\begin{proof}[Candidate-completed part of \cref{thm:exactness-main}]
Use the set of candidate responses as the index set,
$\mathcal A_n=\calY$, and attach to each $a=y\in\calY$
\[
  \widetilde r_{i,n}^y=\widehat r_{i,n}^y\quad(i=1,\ldots,N),
  \qquad
  \xi_n^y(\beta)=L_N^y\bigl(\widehat\lambda_{N,n}^y(\beta)\bigr).
\]
Then $\widetilde\lambda_{i,n}^y=\widehat\lambda_{i,n}^y$, the outer
average of \cref{lem:riskspace-app} is $\widetilde A_n^y=A_{n,y}$, and
the lemma's error $\varepsilon_{i,n}$ equals $e_{i,n}^{\CC}$, since both
take the supremum over $y\in\calY$. The consistency conditions of
\cref{lem:riskspace-app} are thus the assumed ones, and its two
conclusions state that, for this index set,
\[
  \kappa_n=\sup_y\sup_{\beta\in\mathcal I}|A_{n,y}(\beta)-\beta|\pto0,
  \qquad
  \psi_n=\sup_y\sup_{\beta\in\mathcal I}
    |r_{x_0}(\widehat\lambda_{N,n}^y(\beta))-\beta|\pto0.
\]
These are the hypotheses of \cref{lem:boundary-app} with the same index
set $\mathcal A_n=\calY$, certificates $\widetilde A_n^y=A_{n,y}$, and
deployment maps $t_n^y=\widehat\lambda_{N,n}^y$, which are non-decreasing
and non-increasing in $\beta$, respectively, by \cref{lem:outer-app}.
With this index set, $\widetilde{\cal F}_n^y=\calF_{n,y}$, which is
nonempty by terminal feasibility, $\widetilde\beta_n(y)=\sup\calF_{n,y}$,
and $t_n^{y,\circ}=\lambda_{N,n}^{\circ}(y)$. The lemma therefore gives
\[
  \sup_y|\sup\calF_{n,y}-\alpha|\pto0,
  \qquad
  \sup_y|r_{x_0}(\lambda_{N,n}^{\circ}(y))-\alpha|\pto0.
\]
For the least common deployment, continuity and monotonicity on the
compact interval $\Lambda$ imply
\[
  r_{x_0}\!\left(\sup_y\lambda_{N,n}^{\circ}(y)\right)
  =\inf_y r_{x_0}(\lambda_{N,n}^{\circ}(y)).
\]
Indeed, approximate the supremum by a sequence of candidate thresholds
and use continuity. Consequently,
$|r_{x_0}(\widehat\lambda_n^{\CC})-\alpha|
\leq\sup_y|r_{x_0}(\lambda_{N,n}^{\circ}(y))-\alpha|$, proving both
candidate-completed conclusions.
\end{proof}
 
\begin{proof}[Envelope part of \cref{thm:exactness-main}]
For \cref{lem:riskspace-app}, use the envelope signs as the index set,
$\mathcal A_n=\{-,+\}$, and attach to each $\sigma\in\{-,+\}$
\[
  \widetilde r_{i,n}^\sigma=\widehat r_{i,n}^\sigma\quad(i=1,\ldots,N),
  \qquad
  \xi_n^-(\beta)=\overline q_n\bigl(\widehat\lambda_{N,n}^-(\beta)\bigr),
  \qquad
  \xi_n^+\equiv0.
\]
Both curves vanish at $\lambda_{\max}$, and the lemma's error
$\varepsilon_{i,n}$ equals $e_{i,n}^{\ENV}$, since both take the maximum
over $\sigma\in\{-,+\}$. We use one conclusion per index: the outer
average for $\sigma=-$ is $\widetilde A_n^-=U_{\ENV,n}$, and the test-row
conclusion for $\sigma=+$ concerns $\widehat\lambda_{N,n}^+$; the choice
of $\xi_n^+$ is immaterial. Hence
\[
  \kappa_n=\sup_{\beta\in\mathcal I}|U_{\ENV,n}(\beta)-\beta|\pto0,
  \qquad
  \psi_n=\sup_{\beta\in\mathcal I}
    |r_{x_0}(\widehat\lambda_{N,n}^+(\beta))-\beta|\pto0.
\]
These are the hypotheses of \cref{lem:boundary-app} with a singleton
index set, so the suprema over $a$ are vacuous, certificate
$\widetilde A_n=U_{\ENV,n}$, and deployment map
$t_n=\widehat\lambda_{N,n}^+$. The certificate uses lower-envelope
thresholds and the deployment map the upper-envelope one, which the
lemma permits because it takes them as separate inputs. As in
\cref{lem:outer-app}, $U_{\ENV,n}$ is non-decreasing and
$\widehat\lambda_{N,n}^+$ is non-increasing, since $L_i$ and
$\overline q_n$ are non-increasing in $\lambda$. Here
$\widetilde{\cal F}_n=\calF_{\ENV,n}$, which is nonempty once
$N\alpha\geq B$ by terminal feasibility; hence, for all sufficiently
large $n$, nonemptiness holds and
$t_n^\circ=\widehat\lambda_{\ENV,n}$. The lemma gives
\[
  \sup\calF_{\ENV,n}\pto\alpha,
  \qquad
  r_{x_0}(\widehat\lambda_{\ENV,n})\pto\alpha.
\]
\end{proof}

\section{Proof of Proposition~\ref{prop:box-main}}
\label{app:box}

\begin{proof}
Write
\[
  K_{ij,n}=\one\{\|X_i-X_j\|_\infty\leq h_n\},
  \qquad
  M_{i,n}=\sum_{j=1}^nK_{ij,n}.
\]
The row denominator is $M_{i,n}+K_{iN,n}$.
Since $K_{ii,n}=1$, every row sum and every diagonal weight are strictly
positive, even when a center has no other neighbors.

\paragraph{Uniformly growing calibration neighborhoods}
Let
\[
  p_n(x)=P_X\{\|X-x\|_\infty\leq h_n\}.
\]
For all sufficiently large $n$, $h_n\leq1$. A box of radius $h_n$
centered anywhere in $[0,1]^d$ has intersection volume at least $h_n^d$
with that cube. Thus the density lower bound implies
\[
  \inf_{x\in[0,1]^d}p_n(x)\geq c_0h_n^d
\]
for a constant $c_0>0$.
For $i\leq n$, conditional on $X_i$,
$M_{i,n}$ has distribution $1+\operatorname{Bin}(n-1,p_n(X_i))$.
For the fixed test center,
$M_{N,n}\sim\operatorname{Bin}(n,p_n(x_0))$.
Chernoff bounds and a union bound therefore give constants $c_1,c_2>0$
such that, for all sufficiently large $n$,
\[
  \Pp\{\min_i M_{i,n}<c_1nh_n^d\}
  \leq (n+1)\exp(-c_2nh_n^d)\longrightarrow0.
\]
In particular, the event
\begin{equation}
  E_n=\{\min_iM_{i,n}\geq c_1nh_n^d\}
  \quad\text{satisfies}\quad \Pp(E_n)\longrightarrow1.
  \label{eq:min-neighbors-app}
\end{equation}

\paragraph{Uniform approximation of the calibration-only curves}
Define
\[
  \overline r_{i,n}(\lambda)
  =\frac1{M_{i,n}}\sum_{j=1}^nK_{ij,n}L(Z_j,\lambda),
  \qquad
  m_{i,n}(\lambda)
  =\frac1{M_{i,n}}\sum_{j=1}^nK_{ij,n}r_{X_j}(\lambda).
\]
Since $K_{ii,n}=1$, every calibration row has $M_{i,n}\geq1$. Only the
test row can have $M_{N,n}=0$; both curves are then set to zero, and this
case does not occur on $E_n$.
The deterministic localization bias on $E_n$ satisfies
\[
  \max_i\sup_{\lambda\in\Lambda}
  |m_{i,n}(\lambda)-r_{X_i}(\lambda)|
  \leq\omega_r(h_n)\longrightarrow0,
\]
where
\[
  \omega_r(h)=
  \sup_{\substack{x,x'\in[0,1]^d,\ \|x-x'\|_\infty\leq h\\
                    \lambda\in\Lambda}}
  |r_x(\lambda)-r_{x'}(\lambda)|,
\]
which tends to zero as $h\to0$ because $(x,\lambda)\mapsto r_x(\lambda)$ is
uniformly continuous on the compact set $[0,1]^d\times\Lambda$.

Fix $\epsilon>0$. The same uniform continuity supplies a finite grid
$\lambda_{\min}=\lambda_0<\cdots<\lambda_J=\lambda_{\max}$ such that
\[
  \sup_x\{r_x(\lambda_k)-r_x(\lambda_{k+1})\}\leq\epsilon
  \qquad(k=0,\ldots,J-1).
\]
Conditional on all calibration covariates, the losses at any fixed
parameter are independent, lie in $[0,B]$, and have means
$r_{X_j}(\lambda)$. For every $t>0$, Hoeffding's inequality and a union
bound over centers and grid points give, on $E_n$,
\[
  \Pp\!\left\{
    \max_{i,k}|\overline r_{i,n}(\lambda_k)-m_{i,n}(\lambda_k)|>t
    \,\middle|\,X_1,\ldots,X_n
  \right\}
  \leq
  2N(J+1)\exp\!\left(-\frac{2c_1nh_n^dt^2}{B^2}\right).
\]
The right-hand side tends to zero because
$nh_n^d/\log n\to\infty$.
This conditional argument includes the self-observation at calibration
centers; it does not require leaving it out.

Both $\overline r_{i,n}$ and $r_{X_i}$ are non-increasing, so interpolation
between adjacent grid points yields
\[
  \max_i\sup_{\lambda\in\Lambda}
  |\overline r_{i,n}(\lambda)-r_{X_i}(\lambda)|
  \leq
  \max_{i,k}|\overline r_{i,n}(\lambda_k)-r_{X_i}(\lambda_k)|
  +\epsilon
\]
on $E_n$.
Combining the concentration bound, the bias bound, and
$\Pp(E_n)\to1$, then letting $\epsilon\downarrow0$, proves
\begin{equation}
  \max_i\sup_{\lambda\in\Lambda}
  |\overline r_{i,n}(\lambda)-r_{X_i}(\lambda)|\pto0.
  \label{eq:local-average-app}
\end{equation}

\paragraph{Candidate and envelope contributions}
On $E_n$,
\[
  w_{iN,n}=\frac{K_{iN,n}}{M_{i,n}+K_{iN,n}},
  \qquad
  \max_iw_{iN,n}\leq\frac1{\min_iM_{i,n}}
                 \leq\frac1{c_1nh_n^d}\longrightarrow0.
\]
Together with $\Pp(E_n)\to1$, this proves
$\max_iw_{iN,n}\pto0$. The same bound holds for
$\max_iw_{ii,n}$, so positive self-weights are compatible with
asymptotically vanishing self-mass.
The exact candidate decomposition is
\[
  \widehat r_{i,n}^y(\lambda)
  =(1-w_{iN,n})\overline r_{i,n}(\lambda)
    +w_{iN,n}q_y(\lambda).
\]
All losses and population risks lie in $[0,B]$, so, uniformly in $y$,
\[
  e_{i,n}^{\CC}
  \leq\sup_{\lambda\in\Lambda}
          |\overline r_{i,n}(\lambda)-r_{X_i}(\lambda)|
       +Bw_{iN,n}.
\]
The same decomposition holds for each envelope curve after replacing
$q_y$ by $q_n^-$ or $q_n^+$. Since those curves also take values in
$[0,B]$, the same bound holds for $e_{i,n}^{\ENV}$.
Equation~\eqref{eq:local-average-app} and the vanishing candidate weights
therefore prove both maximum-error conclusions.

\end{proof}

\begin{figure}[htbp]
  \centering
  \includegraphics[width=\linewidth]{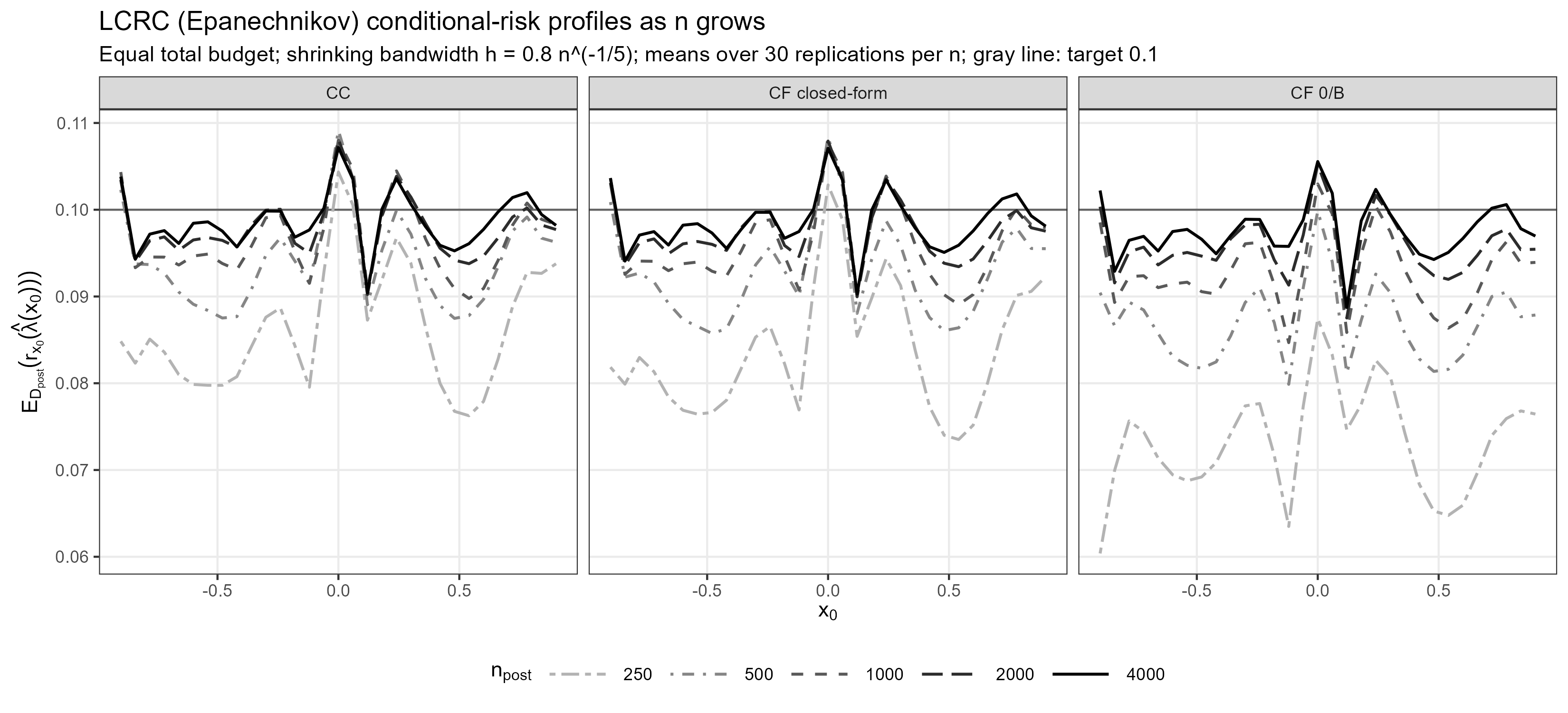}
  \caption{Conditional-risk profiles of Epanechnikov LCRC as $n$ grows, $h_n=0.8n^{-1/5}$, 30 samples per $n$. Panels: candidate-completed
  (CC) and the two-envelope rule with closed-form and crude ($0/B$) envelopes.
  The gray line marks $\alpha=0.1$.}
  \label{fig:lcrc-profiles-by-n}
\end{figure}

\section{Synthetic data simulation: Full Result and Additional Details}
\label{app:synthetic}

The oracle selects the smallest radius attaining conditional risk at most
$\alpha$ under the known data-generating process. 
LCRC uses either the Gaussian localizer $K(u)=\exp(-u^2/2)$ with bandwidth $h=0.35$ (to match the RKHS below), or the Epanechnikov localizer
$K(u)=(1-u^2)_+$ with bandwidth $h_n=0.8n^{-1/5}$, where $n$ is the calibration sample size.

The AA-CRC comparisons use learned Random-Forest (RF) leaf indicators and a prespecified Gaussian reproducing kernel Hilbert space (RKHS) as the function classes.
The RF predicts the absolute-residual target using
10 bootstrap regression trees, maximum depth 3, and
\texttt{min.node.size}$=20$; terminal-leaf indicators are divided by 10 so that each embedding row sums to one.
The RKHS analogue combines the construction of
\citet{gibbs2025conditional} with the general-loss objectives of
\citet{blot2025aacrc}, using $f=b+g$, $g\in\mathcal H_{K_s}$,
$K_s(x,x')=\exp\{-(x-x')^2/(2s^2)\}$ with $s=0.35$, an unpenalized
intercept, and penalty $(\rho/2)\|g\|_{K_s}^2$ with $\rho=0.005$.

Table~\ref{tab:synthetic_equal_budget} contains the result of the equal-total-budget setting, and table~\ref{tab:synthetic_equal_calibration} reports the result of the equal-calibration-size setting. 

\subsection{Asymptotic performance of LCRC}

\subsubsection{Conditional-risk profiles as \texorpdfstring{$n$}{n} grows}
To examine the conditional exactness of \Cref{thm:exactness-main} empirically,
we repeat the profile study for LCRC with the Epanechnikov localizer at
$n\in\{250,500,1000,2000,4000\}$. The data-generating process, the fitted
predictor $\widehat m$, the loss, and the implementation are those of the main
study. LCRC calibrates on $n$ observations with
bandwidth $h_n=0.8n^{-1/5}$, which satisfies $h_n\to0$ and $nh_n/\log n\to\infty$,
the bandwidth conditions of \Cref{prop:box-main} (stated there for the box
localizer). For each $n$ we draw 30 post-training samples. Within each sample we
compute, at the 31 equally spaced covariates $x_0\in[-0.9,0.9]$ of the profile
study, the candidate-completed threshold and the two-envelope thresholds with the
closed-form envelopes and with the crude envelopes, and record the exact conditional risk
$r_{x_0}(\widehat\lambda(x_0))$. The random seeds are those of the profile study,
so the samples at $n=500$ are the ones used there.
\Cref{fig:lcrc-profiles-by-n} plots, for each variant, the Monte Carlo average of
$r_{x_0}(\widehat\lambda(x_0))$ against $x_0$, one curve per $n$. Because
every fit builds an $(n+1)\times(n+1)$ localization matrix, the cost grows
quadratically in $n$, which limits this study to a few thousand observations.

\subsubsection{Large-\texorpdfstring{$n$}{n} check at \texorpdfstring{$x_0=0$}{x0=0}}
The profiles approach $\alpha$ over most of the grid but keep an excess near
$x_0=0$ for every $n\le4000$. There the latent mean $\mu$ is steepest and crosses
the quantization thresholds $\pm0.5$ at $x\approx\pm0.12$. At a fixed radius,
$r_x(\lambda)$ therefore changes on a scale shorter than every bandwidth used
($h_n\geq0.15$), and the localization-bias term in the error decomposition of
\Cref{sec:conditional} decays slowly. To check that the excess vanishes, we
evaluate the candidate-completed threshold at $x_0=0$ alone for
$n=4000\cdot4^k$, $k=0,\ldots,6$ (up to about $1.6\times10^7$), with 200 samples
per $n$.

The full procedure is infeasible at these sizes, so we compute only the test
center's part of it. The test center's inner threshold
$\widehat\lambda_N^y(\beta)$ in \eqref{eq:inner-main} depends only on
observations with $w_{Nj}>0$, that is, those within $h_n$ of $x_0$. The remaining
observations affect $\lambda_N^\circ(y)$ only through the feasible set $\calF_y$,
that is, through the outer average $A_y$ in \eqref{eq:outer-average-main}. The
approximation fixes the outer level at $\alpha$ and deploys
$\sup_y\widehat\lambda_N^y(\alpha)$, which requires only the observations in the
window $\{|x-x_0|<h_n\}$. These are simulated directly: their number is
$\mathrm{Binomial}(n,\Pp\{|X-x_0|<h_n\})$, their covariates are uniform on the
window, and their responses follow the data-generating process. This reproduces
the joint law of the window observations in a full sample of size $n$, at a cost
proportional to $nh_n$ rather than $n^2$.

For $n\le4000$, where the full procedure was practicable, we compare the
approximation with the exact candidate-completed threshold on the 30 samples per
$n$ of the profile study. At every $n$, their average conditional risks at
$x_0=0$ differ by at most $10^{-4}$. The average absolute difference between the
two thresholds decreases from $0.0022$ at $n=250$ to $0.0007$ at $n=4000$ (upper
block of \Cref{tab:lcrc-x0-large-n}). Beyond $n=4000$, only the approximation is
computed (lower block). There, the average conditional risk at $x_0=0$ decreases
from $0.1071$ at $n=4000$ to $0.1009$ at $n\approx10^6$ and $0.1003$ at
$n\approx1.6\times10^7$. The excess near $x_0=0$ thus vanishes as $h_n\to0$, as
\Cref{thm:exactness-main} predicts, but only at large sample sizes.

\begin{table}[htbp]
\centering
\caption{Average conditional risk of candidate-completed Epanechnikov LCRC at
$x_0=0$ ($\alpha=0.1$, $h_n=0.8n^{-1/5}$); $nh_n$ is the expected number of
observations within $h_n$ of $x_0$. Upper block: the 30 samples per $n$ of the
profile study, on which both the exact procedure and the approximation with the
outer level fixed at $\alpha$ are computed. Lower block: 200 samples per $n$, approximation only.}
\label{tab:lcrc-x0-large-n}
\begin{tabular}{rrrcc}
\toprule
$n$ & $h_n$ & $nh_n$ & Exact & Approximation \\
\midrule
250            & 0.265 & 66        & 0.1043 & 0.1042 \\
500            & 0.231 & 115       & 0.1091 & 0.1091 \\
1{,}000        & 0.201 & 201       & 0.1080 & 0.1079 \\
2{,}000        & 0.175 & 350       & 0.1081 & 0.1080 \\
4{,}000        & 0.152 & 609       & 0.1072 & 0.1071 \\
\midrule
4{,}000        & 0.152 & 609       & --     & 0.1071 \\
16{,}000       & 0.115 & 1{,}847   & --     & 0.1045 \\
64{,}000       & 0.087 & 5{,}598   & --     & 0.1028 \\
256{,}000      & 0.066 & 16{,}970  & --     & 0.1017 \\
1{,}024{,}000  & 0.050 & 51{,}443  & --     & 0.1009 \\
4{,}096{,}000  & 0.038 & 155{,}947 & --     & 0.1006 \\
16{,}384{,}000 & 0.029 & 472{,}744 & --     & 0.1003 \\
\bottomrule
\end{tabular}
\end{table}

\begin{table}[htbp]
\centering
\caption{Synthetic performance under the equal-total-budget setting, $n=500$.
Achieved true conditional risk $r_x(\widehat{\lambda}(x))$ and
calibrated radius $\widehat{\lambda}(x)$ reported.
CC refers to candidate-completed versions and CF refers to candidate-free versions.}
\label{tab:synthetic_equal_budget}

\small
\setlength{\tabcolsep}{6pt}
\renewcommand{\arraystretch}{1.08}

\begin{adjustbox}{max width=\columnwidth}
\begin{tabular}{@{}llrrrr@{}}
\toprule
& &
\multicolumn{2}{c}{Conditional risk}
& \multicolumn{2}{c}{Radius} \\
\cmidrule(lr){3-4}
\cmidrule(l){5-6}
Method
& Variant
& Mean
& 5th--95th pct.
& Mean
& 5th--95th pct. \\
\midrule

Conditional oracle
&
& 0.1000
& [0.1000, 0.1000]
& 0.365
& [0.152, 0.589] \\

Global CRC
&
& 0.0986
& [0.0635, 0.1359]
& 0.380
& [0.348, 0.423] \\[2pt]

LCRC
& CC
& 0.0975
& [0.0810, 0.1161]
& 0.379
& [0.195, 0.551] \\

(Gaussian)
& CF(closed-form)
& 0.0963
& [0.0796, 0.1152]
& 0.387
& [0.201, 0.557] \\

&
CF(0/B)
& 0.0935
& [0.0773, 0.1115]
& 0.403
& [0.218, 0.578] \\[2pt]

LCRC
& CC
& 0.0941
& [0.0777, 0.1140]
& 0.402
& [0.174, 0.636] \\

(Epanechnikov)
& CF(closed-form)
& 0.0928
& [0.0763, 0.1128]
& 0.409
& [0.182, 0.643] \\

&
CF(0/B)
& 0.0870
& [0.0713, 0.1058]
& 0.447
& [0.205, 0.695] \\[2pt]

AA-CRC
& RF, CC
& 0.0822
& [0.0525, 0.1123]
& 0.480
& [0.199, 0.762] \\

&
RF, CF
& 0.0701
& [0.0351, 0.1018]
& 0.567
& [0.244, 0.913] \\[2pt]

Gibbs + AA-CRC
& fixed-RKHS, CC
& 0.0963
& [0.0810, 0.1136]
& 0.386
& [0.184, 0.579] \\

&
fixed-RKHS, CF
& 0.0931
& [0.0781, 0.1094]
& 0.406
& [0.197, 0.607] \\

\bottomrule
\end{tabular}
\end{adjustbox}
\end{table}

\begin{table}[htbp]
\centering
\caption{Synthetic performance under the equal-calibration-size setting, $n=500$.
Achieved true conditional risk $r_x(\widehat{\lambda}(x))$ and
calibrated radius $\widehat{\lambda}(x)$ reported.
CC refers to candidate-completed versions and CF refers to candidate-free versions.}
\label{tab:synthetic_equal_calibration}

\small
\setlength{\tabcolsep}{6pt}
\renewcommand{\arraystretch}{1.08}

\begin{adjustbox}{max width=\columnwidth}
\begin{tabular}{@{}llrrrr@{}}
\toprule
& &
\multicolumn{2}{c}{Conditional risk}
& \multicolumn{2}{c}{Radius} \\
\cmidrule(lr){3-4}
\cmidrule(l){5-6}
Method
& Variant
& Mean
& 5th--95th pct.
& Mean
& 5th--95th pct. \\
\midrule

Conditional oracle
&
& 0.1000
& [0.1000, 0.1000]
& 0.365
& [0.152, 0.589] \\

Global CRC
&
& 0.0980
& [0.0624, 0.1347]
& 0.384
& [0.335, 0.437] \\[2pt]

LCRC
& CC
& 0.0968
& [0.0786, 0.1173]
& 0.384
& [0.202, 0.555] \\

(Gaussian)
& CF(closed-form)
& 0.0951
& [0.0769, 0.1159]
& 0.394
& [0.212, 0.566] \\

&
CF(0/B)
& 0.0915
& [0.0745, 0.1106]
& 0.417
& [0.232, 0.589] \\[2pt]

LCRC
& CC
& 0.0926
& [0.0750, 0.1152]
& 0.411
& [0.181, 0.638] \\

(Epanechnikov)
& CF(closed-form)
& 0.0909
& [0.0736, 0.1139]
& 0.421
& [0.190, 0.648] \\

&
CF(0/B)
& 0.0834
& [0.0651, 0.1041]
& 0.470
& [0.224, 0.709] \\[2pt]

AA-CRC
& RF, CC
& 0.0822
& [0.0525, 0.1123]
& 0.480
& [0.199, 0.762] \\

&
RF, CF
& 0.0701
& [0.0351, 0.1018]
& 0.567
& [0.244, 0.913] \\[2pt]

Gibbs + AA-CRC
& fixed-RKHS, CC
& 0.0951
& [0.0801, 0.1161]
& 0.394
& [0.186, 0.594] \\

&
fixed-RKHS, CF
& 0.0908
& [0.0748, 0.1106]
& 0.420
& [0.208, 0.625] \\

\bottomrule
\end{tabular}
\end{adjustbox}
\end{table}

\section{Phenotype-based gene prioritization: Additional results and details}
\label{app:pheno}

For both losses, LCRC uses the endpoint envelopes
$\underline q(\lambda)=\mathbf{1}\{0\leq \lambda < 1\}$ and
$\overline q(\lambda)=\mathbf{1}\{\lambda<K\}$, where $K$ is the maximum size of the Exomiser ranking list.
For each loss and split, AA-CRC fits 10 bootstrap regression trees with
maximum depth 3, minimum leaf size 20, and
\texttt{max\_features}=\texttt{sqrt}.
The target is the normalized smallest $\lambda$
at which that case's loss is at most $\alpha$.
The candidate-free integrated step-loss objective is solved without a penalty term.

Table~\ref{tab:exomiser-equal-calibration} reports the result of the equal-calibration-size setting. 

\begin{table}[htbp]
\centering
\caption{Phenotype-based gene prioritization under the equal-calibration-size setting over 13 random holdouts.}
\label{tab:exomiser-equal-calibration}
\small
\setlength{\tabcolsep}{10pt}
\renewcommand{\arraystretch}{1.12}

\begin{tabular}{
    l
    S[table-format=1.4]
    S[table-format=3.0]
    S[table-format=3.1]
    S[table-format=3.0]
    S[table-format=3.0]
    S[table-format=4.1]
}
\toprule
\multicolumn{1}{l}{\multirow{2}{*}{Method}}
& \multicolumn{1}{c}{\multirow{2}{*}{\shortstack{Mean empirical loss}}}
& \multicolumn{5}{c}{Prediction-set size} \\
\cmidrule(lr){3-7}
&
&
{$Q_{0.05}$}
& {$Q_{0.25}$}
& {$Q_{0.50}$}
& {$Q_{0.75}$}
& {$Q_{0.95}$} \\
\midrule

\multicolumn{7}{l}{\textit{FNR calibration ($\alpha=0.1$)}} \\[1pt]

Global CRC
& 0.0946
& 255
& 280
& 280
& 288
& 309 \\

LCRC
& 0.0938
& 29
& 70
& 134
& 200
& 369 \\

AA-CRC
& 0.0840
& 53
& 158
& 252
& 482
& 1291 \\

\midrule

\multicolumn{7}{l}{
\textit{GO distance-to-set loss calibration ($\alpha=0.1$)}
} \\[1pt]

Global CRC
& 0.0934
& 45
& 48
& 50
& 51
& 56 \\

LCRC
& 0.0880
& 13
& 25
& 37
& 46
& 124 \\

AA-CRC
& 0.0722
& 6
& 37.8
& 66
& 92
& 118.1 \\

\bottomrule
\end{tabular}
\end{table}

\section{Protein-Family Retrieval: Additional Results and Details}
\label{app:protein}

For both losses, LCRC uses the endpoint
envelopes $\underline q(\lambda)=\one\{0\leq \lambda < 1\}$ and
$\overline q(\lambda)=\one\{\lambda<K\}$. 
For each loss and split, AA-CRC fits 10 bootstrap regression trees. The trees have maximum depth 3, minimum leaf size 20, and \texttt{max\_features}=\texttt{sqrt}. 

Table~\ref{tab:protein-equal-calibration} reports the result of the equal-calibration-size setting. 

\paragraph{Features for AA-CRC.}
All 39 features are label-free functions of the retrieval output. Write
$d_{x,j}=1-S(x,u_{x,j})$ and $e_j(x)=d_{x,j}-d_{\min}+\delta$, where $d_{\min}$
is the smallest top-1 distance over all queries and $\delta$ is 1\% of the
median of $d_{x,1}-d_{\min}$. The features are:
\begin{itemize}
\item $\log e_1(x)$
\item $\log\{e_j(x)/e_1(x)\}$ at the 13 ranks $j=2$, 3, 5, 10, 20, 50, 100, 200,
500, $10^3$, $2\cdot10^3$, $5\cdot10^3$ and $10^4$
\item $\log\bigl(1+\#\{j:e_j(x)\leq m\,e_1(x)\}\bigr)$ for $m=1.5$, 2, 3, 5 and 10
\item the first 20 components of a truncated SVD of the normalized profiles
$p(x)/\|p(x)\|$, computed over all queries.
\end{itemize}

\begin{table}[htbp]
\centering
\caption{Protein-family retrieval with Protein-Vec under the equal-calibration-size setting over 10 random holdouts.}
\label{tab:protein-equal-calibration}
\small
\setlength{\tabcolsep}{10pt}
\renewcommand{\arraystretch}{1.12}

\begin{tabular}{
    l
    S[table-format=1.3]
    S[table-format=5.0]
    S[table-format=5.0]
    S[table-format=5.0]
    S[table-format=5.0]
    S[table-format=5.0]
}
\toprule
\multicolumn{1}{l}{\multirow{2}{*}{Method}}
& \multicolumn{1}{c}{\multirow{2}{*}{\shortstack{Mean empirical loss}}}
& \multicolumn{5}{c}{Prediction-set size} \\
\cmidrule(lr){3-7}
&
&
{$Q_{0.05}$}
& {$Q_{0.25}$}
& {$Q_{0.50}$}
& {$Q_{0.75}$}
& {$Q_{0.95}$} \\
\midrule

\multicolumn{7}{l}{\textit{Exact-match FNR calibration ($\alpha=0.1$)}} \\[1pt]

Global CRC
& 0.096 & 907 & 939 & 939 & 939 & 1007 \\

LCRC
& 0.091 & 87 & 287 & 640 & 1079 & 2670 \\

AA-CRC
& 0.0735 & 421 & 789 & 1285 & 1758 & 5858 \\

\midrule

\multicolumn{7}{l}{\textit{Partial-match FNR calibration ($\alpha=0.1$)}} \\[1pt]

Global CRC
& 0.095 & 2092 & 2166 & 2243 & 2323 & 2323 \\

LCRC
& 0.102 & 237 & 736 & 1529 & 2579 & 11942 \\

AA-CRC
& 0.0865 & 1079 & 1774 & 3783 & 7021 & 13517 \\

\bottomrule
\end{tabular}
\end{table}

\newpage
\section{Random Forest sensitivity for AA-CRC} 
\label{app:rf-sensitivity}

\paragraph{Forest configurations.}
\Cref{tab:rf-configurations} contains the other random forest configurations tested. All
six use the same holdouts, learning and calibration sets, features, and forest
seed. 

\Cref{tab:rf-hpo-fnr} contains results for the FNR calibration of phenotype-based gene prioritization task. \Cref{tab:rf-hpo-go} contains results for the GO-based loss. 

\Cref{tab:protein-forests-exact} contains results for the exact-match calibration of protein-family retrieval. \Cref{tab:protein-forests-partial} contains results for the partial-match loss. 

\vspace{2cm}

\begin{table}[htbp]
\centering
\caption{Random forest configurations considered}
\label{tab:rf-configurations}
\small
\setlength{\tabcolsep}{4pt}

\begin{tabular}{
    @{}
    l
    r
    r
    r
    r
    @{}
}
\toprule
Configuration
& Trees
& Depth
& Min. leaf
& Max. features \\
\midrule

\texttt{leaf8\_25\_3}
& 25 & 3 & 8 & sqrt \\

\texttt{leaf20\_25\_3}
& 25 & 3 & 20 & sqrt \\

\texttt{leaf40\_25\_3}
& 25 & 3 & 40 & sqrt \\

\texttt{depth2\_25\_leaf20}
& 25 & 2 & 20 & sqrt \\

\texttt{trees10\_d3\_leaf20}
& 10 & 3 & 20 & sqrt \\

\texttt{features50pct\_25\_3\_leaf20}
& 25 & 3 & 20 & 0.5 \\

\bottomrule
\end{tabular}
\end{table}

\vspace{2cm}
\begin{table}[htbp]
\centering
\caption{Results under FNR calibration for the phenotype-based gene prioritization task}
\label{tab:rf-hpo-fnr}
\small

\begin{tabular*}{\linewidth}{
@{\extracolsep{\fill}}
l
S[table-format=1.4]
S[table-format=2.0]
S[table-format=3.1]
S[table-format=3.0]
S[table-format=3.1]
S[table-format=4.1]
@{}
}
\toprule
\multirow{2}{*}{Configuration}
& \multicolumn{1}{c}{\multirow{2}{*}{\shortstack{Mean empirical loss}}}
& \multicolumn{5}{c}{Set size} \\
\cmidrule(lr){3-7}
& 
& {$Q_{0.05}$}
& {$Q_{0.25}$}
& {$Q_{0.50}$}
& {$Q_{0.75}$}
& {$Q_{0.95}$} \\
\midrule

\texttt{leaf8\_25\_3}
& 0.0730 & 49 & 193 & 284 & 461.5 & 4970 \\

\texttt{leaf20\_25\_3}
& 0.0620 & 69 & 193 & 294 & 603.5 & 2240.2 \\

\texttt{leaf40\_25\_3}
& 0.0780 & 53 & 183 & 305 & 438.2 & 1922.1 \\

\texttt{depth2\_25\_leaf20}
& 0.0840 & 27 & 168 & 284 & 468 & 1807 \\

\texttt{trees10\_d3\_leaf20}
& 0.0840 & 53 & 158 & 252 & 482 & 1291 \\

\texttt{features50pct\_25\_3\_leaf20}
& 0.0740 & 5 & 165 & 280 & 636 & 4740 \\

\bottomrule
\end{tabular*}
\end{table}

\newpage
\begin{table}[htbp]
\centering
\caption{Results under GO calibration for the phenotype-based gene prioritization task}
\label{tab:rf-hpo-go}
\small

\begin{tabular*}{\linewidth}{
@{\extracolsep{\fill}}
l
S[table-format=1.4]
S[table-format=2.0]
S[table-format=3.1]
S[table-format=3.0]
S[table-format=3.1]
S[table-format=4.1]
@{}
}
\toprule
\multirow{2}{*}{Configuration}
& \multicolumn{1}{c}{\multirow{2}{*}{\shortstack{Mean empirical loss}}}
& \multicolumn{5}{c}{Set size} \\
\cmidrule(lr){3-7}
&
& {$Q_{0.05}$}
& {$Q_{0.25}$}
& {$Q_{0.50}$}
& {$Q_{0.75}$}
& {$Q_{0.95}$} \\
\midrule

\texttt{leaf8\_25\_3}
& 0.0653 & 8 & 26 & 75 & 89 & 214 \\

\texttt{leaf20\_25\_3}
& 0.0771 & 6 & 33 & 64 & 104 & 175 \\

\texttt{leaf40\_25\_3}
& 0.0677 & 10 & 36.8 & 71 & 96 & 171 \\

\texttt{depth2\_25\_leaf20}
& 0.0834 & 11 & 35 & 64 & 95 & 145 \\

\texttt{trees10\_d3\_leaf20}
& 0.0722 & 6 & 37.8 & 66 & 92 & 118.1 \\

\texttt{features50pct\_25\_3\_leaf20}
& 0.0760 & 3 & 31 & 74 & 117.2 & 265.1 \\

\bottomrule
\end{tabular*}
\end{table}

\vspace{2cm}

\begin{table}[htbp]
\centering
\caption{Results under Exact-family FNR calibration for the protein-family retrieval task}
\label{tab:protein-forests-exact}
\small

\begin{tabular*}{\linewidth}{
@{\extracolsep{\fill}}
l
S[table-format=1.4]
S[table-format=3.1]
S[table-format=4.2]
S[table-format=4.1]
S[table-format=4.2]
S[table-format=5.2]
@{}
}
\toprule
\multirow{2}{*}{Configuration}
& \multicolumn{1}{c}{\multirow{2}{*}{\shortstack{Mean empirical loss}}}
& \multicolumn{5}{c}{Set size} \\
\cmidrule(lr){3-7}
&
& {$Q_{0.05}$}
& {$Q_{0.25}$}
& {$Q_{0.50}$}
& {$Q_{0.75}$}
& {$Q_{0.95}$} \\
\midrule

\texttt{leaf8\_25\_3}
& 0.0415 & 492.1 & 1015.8 & 2021 & 4464.3 & 30119.4 \\

\texttt{leaf20\_25\_3}
& 0.0479 & 484 & 972 & 1611 & 3621.8 & 8728 \\

\texttt{leaf40\_25\_3}
& 0.0543 & 484 & 846 & 1285 & 2147.5 & 5950 \\

\texttt{depth2\_25\_leaf20}
& 0.0599 & 475.2 & 947.3 & 1330 & 2166 & 6186 \\

\texttt{trees10\_d3\_leaf20}
& 0.0735 & 421 & 789 & 1285 & 1758 & 5858.2 \\

\texttt{features50pct\_25\_3\_leaf20}
& 0.0520 & 436 & 846 & 1639 & 3621.75 & 13053.7 \\

\bottomrule
\end{tabular*}
\end{table}

\vspace{2cm}

\begin{table}[htbp]
\centering
\caption{Results under Partial-family FNR calibration for the protein-family retrieval task}
\label{tab:protein-forests-partial}
\small

\begin{tabular*}{\linewidth}{
@{\extracolsep{\fill}}
l
S[table-format=1.4]
S[table-format=4.2]
S[table-format=4.1]
S[table-format=4.1]
S[table-format=5.2]
S[table-format=6.2]
@{}
}
\toprule
\multirow{2}{*}{Configuration}
& \multicolumn{1}{c}{\multirow{2}{*}{\shortstack{Mean empirical loss}}}
& \multicolumn{5}{c}{Set size} \\
\cmidrule(lr){3-7}
&
& {$Q_{0.05}$}
& {$Q_{0.25}$}
& {$Q_{0.50}$}
& {$Q_{0.75}$}
& {$Q_{0.95}$} \\
\midrule

\texttt{leaf8\_25\_3}
& 0.0519 & 1157 & 2405 & 5749.5 & 19449 & 100000 \\

\texttt{leaf20\_25\_3}
& 0.0611 & 1281 & 2670 & 5176 & 10757 & 35850.9 \\

\texttt{leaf40\_25\_3}
& 0.0608 & 1330 & 2263 & 4200 & 8357 & 17249 \\

\texttt{depth2\_25\_leaf20}
& 0.0718 & 939 & 2092 & 4200 & 9038 & 34099.9 \\

\texttt{trees10\_d3\_leaf20}
& 0.0865 & 1079 & 1773.5 & 3783 & 7021.3 & 13516.5 \\

\texttt{features50pct\_25\_3\_leaf20}
& 0.0622 & 1118 & 2243 & 6161 & 14593 & 36560.4 \\

\bottomrule
\end{tabular*}
\end{table}

\end{document}